\documentclass[%
 prx,reprint,nofootinbib,
 amsmath,amssymb,
 aps,
floatfix,superscriptaddress
]{revtex4-2}
\usepackage{float}
\usepackage{graphicx}
\usepackage{dcolumn}
\usepackage{bm}
\usepackage{amsthm} 
\usepackage{siunitx}
\usepackage{physics}
\usepackage{xcolor}
\usepackage{booktabs}
\usepackage{colortbl}
\usepackage[caption=false]{subfig}
\usepackage[export]{adjustbox}
\usepackage{comment}

\newcommand{\q}{\hat{q}}
\newcommand{\p}{\hat{p}}

\usepackage{hyperref}
\hypersetup{
        colorlinks=false
}

\usepackage{nicematrix}
\NiceMatrixOptions{
code-for-first-row = \color{black} ,
code-for-last-row = \color{black} ,
code-for-first-col = \color{black} ,
code-for-last-col = \color{black}
}

\AtBeginDocument{\RenewCommandCopy\qty\SI}
\newcommand{\aop}{\hat{a}}
\newcommand{\adag}{\hat{a}^\dagger}

\newcommand{\uop}{\hat{u}}
\newcommand{\vop}{\hat{v}}

\newcommand{\ueps}{\hat{u}_{\varepsilon}}

\newcommand{\veps}{\hat{v}_{\varepsilon}}

\newcommand{\appropto}{\mathrel{\vcenter{
  \offinterlineskip\halign{\hfil$##$\cr
    \propto\cr\noalign{\kern2pt}\sim\cr\noalign{\kern-2pt}}}}}

\makeatletter
\g@addto@macro\onecolumngrid{%
  \def\set@footnotewidth{\onecolumngrid}%
}
\g@addto@macro\twocolumngrid{%
  \def\set@footnotewidth{\set@footnotewidth@two}%
}
\makeatother
\begin{document}

\preprint{APS/123-QED}

\title{Squeezing-invariant bosonic codes}

\author{Mohammad Ayyash}
\thanks{mmayyash@protonmail.com}
\affiliation{%
 Institute for Quantum Computing, University of Waterloo,  Waterloo,
Ontario N2L 3G1, Canada}

\author{Baptiste Royer}
\affiliation{D\'epartement de Physique and Institut Quantique, Universit\'e de Sherbrooke, Sherbrooke, Qu\'ebec J1K 2R1, Canada}

\date{\today}

\begin{abstract}
Gottesman, Kitaev and Preskill (GKP) \textbf{[Phys. Rev. A 64, 012310 (2001)]} \cite{Gottesman_EncodingQubitOsc_2001} constructed a translation-invariant bosonic quantum error-correcting code from the eigenstates of the displacement operator, which possesses a grid structure in the quadrature-variables phase space. In this paper, we construct a squeezing-invariant bosonic code from the eigenstates of the squeezing operator, which we name the \textit{logarithmic grid code}. Remarkably, the code turns out to be the GKP code in a transformed set of conjugate quadrature variables employing a logarithmic transformation on one quadrature. The code suffers from a severe domain pathology: some of its logical operators map physical states to unphysical states, and this pathology is not fixed by any alternative choice of finite-energy regularization. By deforming the squeezing generator, we find an alternative well-behaved approximately squeezing-invariant code that asymptotically recovers the scale-invariance of the pathological code; we name the deformed code the  \textit{ inverse hyperbolic grid code} as it recovers the GKP code structure in a transformed set of quadratures employing an inverse hyperbolic transformation. We analyze the finite-energy deformed codewords. Finally, we study the near-optimal performance of the deformed code under various bosonic noise channels and benchmark it against the GKP and binomial codes. 
We find the deformed code to outperform other codes in correcting strong squeezing noise in a fixed direction, at sufficiently large mean photon number.
\end{abstract}

\maketitle

\onecolumngrid

\section{Introduction}
The vast infinite-dimensional Hilbert space of bosonic quantum systems enables the construction of finite-dimensional subspaces that encode quantum information with specific symmetries such as translational \cite{Gottesman_EncodingQubitOsc_2001} and rotational invariance \cite{Grimsmo_RotSymQC_2020}. Such bosonic quantum error-correcting (QEC) codes offer a promising avenue for hardware-efficient QEC \cite{Joshi_BosonicQIPReview_2021}. Break-even demonstrations, where the logically encoded information lifetime exceeds the physical system's lifetime, have been demonstrated for cat \cite{Ofek_CatBreakeven_2016}, binomial \cite{Hu_BinomialBreakeven_2019} and Gottesman-Kitaev-Preskill (GKP) grid  \cite{Sivak_GKPBreakEven_2023} codes.

Thus far, bosonic code symmetries have relied on translational--- displacement---symmetries such as in GKP codes \cite{Gottesman_EncodingQubitOsc_2001,Harrington_AchRateGaussianChannel_2001,Royer_Multimode_2022,Conrad_GKPLattice_2022} or rotational symmetries (and their multimode Fock-based generalizations) \cite{Michael_BinomialCode_2016,Grimsmo_RotSymQC_2020,Xu_MultimodeRotSym_2024,Ahmed_MultimodeRotSymm_2026}. However, no scale- or squeezing-invariant code has been constructed thus far. One main reason is that the naturally arising error models in most physical systems are not of a squeezing type nor do we have a reason to think they are decomposable in terms of squeezing operators. In the case of rotationally symmetric codes, their Fock support is designed using specific photon-number spacings to detect and correct decay, gain and dephasing events whose characterization is well suited for the Fock basis \cite{Michael_BinomialCode_2016}. For translationally invariant or GKP codes, operators can, in principle, be decomposed in terms of displacement operators (usually a continuum or integral) as coherent states form an overcomplete basis, and in practice, the relevant noise operators can be decomposed as discrete sums of displacement operators whose displacement magnitudes remain within the correctable regions \cite{Gottesman_EncodingQubitOsc_2001}. In the case of a potential squeezing-invariant code, squeezed vacuum states are not a complete basis and generally, arbitrary noise operators cannot be resolved in terms of squeezing operators. However, there are physical systems where squeezing errors do naturally arise. Consider a bosonic system whose quadrature operators get transformed by multiplicative noise, $\q \mapsto \xi \q$, rather than additive noise, $\q\mapsto \q+\xi$, where $\xi$ is a classical random variable. This can arise in optical settings where the position of a cavity mirror fluctuates such as in optomechanical setups \cite{Aspelmeyer_CavityOptomechanics_2014}. Another interesting scenario is that of a gravitational wave passing through a region in which an oscillator is placed where length dilation results in a squeeze up to a rotation \cite{Speliotopoulos_QMLinearizedGravWaves_1995}.

Motivated by the aforementioned physical scenarios in part and by the rich mathematical structure underlying squeezing operators in part, in this paper, we construct a scale- or squeezing-invariant bosonic code. The codewords are constructed from eigenstates of the squeezing operator. Naturally, the squeezing eigenstates and subsequently, the codewords are unnormalizable infinite-energy  states. We find remarkable connections between our code and the GKP code; our squeezing-invariant code is the GKP code in an alternative transformed set of quadrature coordinates. This code turns out to be pathological. We find a deformed alternate code that is well-behaved but no longer exactly squeezing invariant and instead, it asymptotically recovers the exact invariance. Importantly, we uncover a prescription for defining future bosonic codes: a bijective map that yields a pair of transformed conjugate quadrature operators after which an established and studied bosonic code is constructed in the transformed space and then mapped back to the original quadratures. Since a bijective change of quadrature variable is implemented by a (generally non-Gaussian) unitary, the resulting code is a unitary image of the established code; the content of the prescription lies in choosing the map such that a physically relevant noise process becomes, approximately, a correctable error of the established code.

The rest of this paper is structured as follows. Section~\ref{sec:LGC} defines the ideal squeezing-invariant code and its finite-energy regularization and examines underlying mathematical aspects of the code. Furthermore, we discuss the pathology of the code. We also show that it is not possible to construct a bosonic qubit code whose logical Pauli operators are both squeezing operators, since no two squeezing operators anticommute. Section~\ref{sec:IHGC} discusses the deformation of the ideal squeezing-invariant code into an approximately squeezing-invariant code that is well-behaved and pathology-free. In Sec.~\ref{sec:NOF}, we study the near-optimal performance of the two constructed codes under various noise channels; we benchmark their performance against the GKP and binomial codes. Finally, we provide our conclusions and outlook in Sec.~\ref{sec:Conc}.

\section{Logarithmic Grid Code}\label{sec:LGC}

In this section, we define a squeezing-invariant code, which we call the logarithmic grid code. We construct the qubit codewords to be eigenstates of the squeezing operator. We outline the code stabilizers and logical operators and generalize the code to encode a qudit. We also discuss some mathematical aspects of the code. Finally, we highlight the unique nature of composition of squeezing operators that does not allow for desired commutation relations (or braiding) like the displacement operator.

\subsection{Code definition}
\begin{figure}[t]
\centering
\includegraphics[scale=1,trim={0cm 0cm 0cm 0cm}]{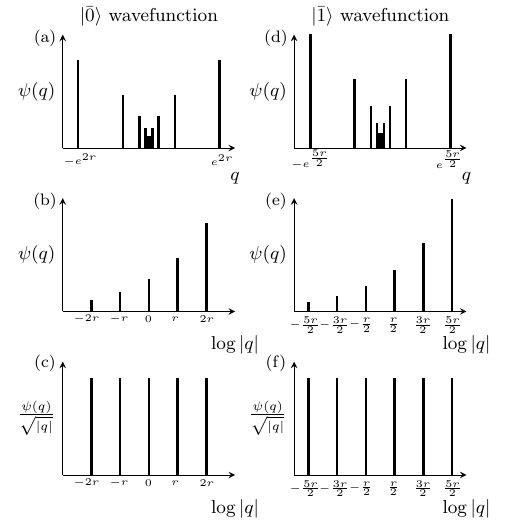}
\caption{\label{fig:CodewordsWaveFunc} {Logarithmic grid code ideal codewords position wavefunctions with linear and logarithmic scaling on the x-axis. Note that in the log-scale plots each peak corresponds to two peaks in the linear scale ($\log|q|$ maps $\pm q$ to the same peak).}}
\end{figure}

We begin by constructing a qubit code from the eigenstates of the squeezing operator. The squeezing operator is defined as \begin{align}
    S(\zeta)=\exp((\zeta a^2- \zeta^* a^{\dagger 2})/2),
\end{align}
where $\zeta=|\zeta|e^{i\phi}$ with $|\zeta|>0$ and $\phi\in[0,2\pi)$ \footnote{ This convention differs from the other common one, $\exp[(\zeta^* a^2-\zeta a^{\dagger 2})/2]$, by $\zeta\to\zeta^*$.} Without loss of generality, we henceforth only deal with squeezing along the $q$ quadrature such that we have a real nonzero squeezing parameter $r$. Since the squeezing operator is unitary, it has (unnormalizable) eigenstates with eigenvalues of modulus 1. To encode a qubit in two of its eigenstates, we seek two orthogonal eigenstates with an identical eigenvalue (+1);
\begin{align}
    \hat{S}(r)\ket{\Psi_{0/1}}=\ket{\Psi_{0/1}}.
\end{align}
By construction, $\hat{S}(r)$ will be a stabilizer of the code; we return to outline the stabilizers defining the code space later below.
Once these states are defined, we take them to be our logical zero and one states; $\ket{\bar{0}}\equiv\ket{\Psi_0}$ and $\ket{\bar{1}}\equiv\ket{\Psi_1}$. We recall the action of squeezing on the quadrature eigenstates,
\begin{align}
    &\hat{S}(r)\ket{q_0}_q=\sqrt{e^{-r}}\ket{e^{-r}q_0}_q,\\&\hat{S}(r)\ket{p_0}_p=\sqrt{e^{r}}\ket{e^{r}p_0}_p,
\end{align}
where $\ket{}_q$ and $\ket{}_p$ are $q$- and $p$-quadrature eigenstates, respectively. With these relations in mind, we seek to construct states that are superpositions of quadrature eigenstates that rescale to themselves.
We construct these states as
\begin{align}
\ket{\bar{0}} = \sum_{k\in\mathbb{Z}} e^{kr/2} \left( \ket{e^{kr}}_q + \ket{-e^{kr}}_q \right)
\end{align}
and
\begin{align}
\ket{\bar{1}} = \sum_{k\in\mathbb{Z}}& e^{(k+1/2)r/2}\bigg( \ket{e^{(k+1/2)r}}_q + \ket{-e^{(k+1/2)r}}_q \bigg).
\end{align}
Then, it is straightforward to verify that $\hat{S}(r)\ket{\bar{0}}=\ket{\bar{0}}$ and $\hat{S}(r)\ket{\bar{1}}=\ket{\bar{1}}$. Given the codeword definitions, we define
\begin{align}
    \bar{Z}\equiv|\q|^{i\frac{2\pi}{r}}=e^{i\frac{2\pi}{r}\log|\q|}
\end{align}
such that $\bar{Z}\ket{\bar{0}}=\ket{\bar{0}}$ and $\bar{Z}\ket{\bar{1}}=-\ket{\bar{1}}.$ Note that $\bar{Z}$ is a highly nonlinear gate generated by $\log|\hat{q}|$; it displaces the variable conjugate to $\log|\hat{q}|$. Then, we define $\bar{X}$ as
\begin{align}
    \bar{X}\equiv \hat{S}(r/2),
\end{align}
with $\bar{X}\ket{\bar{0}}=\ket{\bar{1}}$ and $\bar{X}\ket{\bar{1}}= \ket{\bar{0}}.$ The $q$-quadrature wavefunctions follow from the codeword definitions as
\begin{align}
    \psi_{\bar{j}}(q)=\sum_{k\in\mathbb{Z}}e^{(k+j/2)r/2}\bigg[\delta(q-e^{(k+j/2)r})+\delta(q+e^{(k+j/2)r})\bigg],
\end{align}
whereas the $p$-quadrature wavefunctions are
\begin{align}
    \phi_{\bar{j}}(p)=\frac{1}{\sqrt{2\pi}}\int_{\mathbb{R}}dq \,\psi_{\bar{j}}(q)e^{-iqp}=\sqrt{\frac{2}{\pi}}\sum_{k\in\mathbb{Z}}e^{(k+\bar{j}/2)r/2}\cos(pe^{(k+\bar{j}/2)r}).
\end{align}
Figure~\ref{fig:CodewordsWaveFunc} shows the position wavefunctions of the ideal logarithmic codewords with linear and logarithmic scaling in $q$. We recover the linear spacing between the peaks using $q\mapsto\log|q|$ with further scaling the weight of the peaks by $\sqrt{|q|}$ giving a GKP codeword structure in these transformed coordinates.  Interestingly, there exists an infinite number of peaks in the codewords that are within a sub-Planck region and they are completely unresolvable.

The logarithmic grid code (LGC) is defined by the following stabilizers
\begin{align}
    S_{\bar{Z}}=\bar{Z}^2=|\q|^{i4\pi/r}\qquad \text{and}\qquad S_{\bar{X}}=\bar{X}^2=\hat{S}(r).
\end{align}
Thus, the LGC stabilizer group is generated by these two elements;
\begin{align}
    \mathcal{S}=\langle |\q|^{i4\pi/r},\hat{S}(r)\rangle = \{|\q|^{i4\pi k/r}\hat{S}(lr):k,l\in\mathbb{Z}\}.
\end{align}
We now outline the generators of Clifford and non-Clifford operations. The logical phase and Hadamard gates can be obtained as
\begin{align}
    \bar{P}=e^{i\frac{2\pi}{r^2}(\log|\q|)^2} \qquad \text{and} \qquad
    \bar{H}=\exp\left\{\frac{i\pi}{4}\left[\frac{4\pi}{r^2}(\log|\q|)^2+\frac{r^2}{4\pi}\left(\frac{\q\p+\p\q}{2}\right)^2-1\right]\right\}.
\end{align}
$\bar{H}$ is a quarter rotation in the $(\log|\q|,(\q\p+\p\q)/2)$ plane and acts within each sign sector, $q>0$ and $q<0$.
As for the non-Clifford operations, the $T$ gate can be obtained as
\begin{align}
    \bar{T}=e^{i\frac{4\pi}{r^4} (\log|\q|)^4}.
\end{align}
On the peaks of $\ket{\bar{0}}$ and $\ket{\bar{1}}$, $\bar{P}$ imparts the phases $1$ and $i$ and $\bar{T}$ the phases $1$ and $e^{i\pi/4}$, independently of $k$, as required. The origin of these expressions will become more clear once the connection of this code to the GKP code is made explicit in the following section.

With the code defined, we now consider its natural error model, which consists of errors of the form
\begin{align}
    E_{0}(\tau)=|\q|^{i\tau} \qquad \text{and} \qquad
    E_1(\eta)=S(\eta);
\end{align}
shifts of the variable conjugate to $\log|\q|$ (generated by $\log|\q|$) and (real-valued, $\eta\in\mathbb{R}$) squeezing. Let $E(\tau,\eta)=E_0(\tau)E_1(\eta)$. The Knill-Laflamme conditions \cite{KnillLaflamme_KLCond_1997} state that the error set $\{E(\tau,\eta)\}$ with $|\eta|<r/4$ and $|\tau|<\pi/r$ is a correctable error set when the QEC matrix obeys (see App.~\ref{sec:KL})
\begin{align}
    M^{ab}=P_{\text{code}} E^\dagger(\tau_a,\eta_a) E(\tau_b,\eta_b)P_{\text{code}}=h(a,b)P_{\text{code}}
\end{align}
with $P_{\text{code}}=\sum_j \dyad{\bar{j}}$ being the code space projector and some Hermitian complex matrix $h(a,b)$ that only depends on $\tau_{a/b}$ and $\eta_{a/b}$.

Similarly to the GKP code, one can encode a \textit{qudit} in the LGC by generalizing the logical operators to satisfy the Weyl-Heisenberg commutation relations. The qudit code is defined by $\bar{Z}\equiv|\q|^{i2\pi/r}$ and $\bar{X}\equiv \hat{S}(r/d)$, where $\bar{X}\bar{Z}=\omega\bar{Z}\bar{X}$ with $\omega=e^{i2\pi/d}$; on the codewords below, $\bar{Z}\ket{\bar{j}}=\omega^{j}\ket{\bar{j}}$ and $\bar{X}\ket{\bar{j}}=\ket{\overline{j-1}}$ (mod $d$). Then, the logical qudit codewords are
\begin{align}\label{eq:QuditCodeword}
    \ket{\bar{j}}=\sum_{k\in\mathbb{Z}} e^{(k+j/d)r/2}\left(\ket{e^{(k+j/d)r}}_q+\ket{-e^{(k+j/d)r}}_q\right)
\end{align}
with $j\in\{0,1,\dots,d-1\}.$ The stabilizers for the qudit code are $S_{\bar{Z}}=\bar{Z}^d=|\q|^{i2\pi d/r}$, which reduces to $|\q|^{i4\pi/r}$ for $d=2$, and $S_{\bar{X}}=\bar{X}^d=\hat{S}(r)$.

An important note regarding the logical operators is the issue of domain. Some of the logical operators, e.g. $\bar{Z}$, are unitary on a domain that excludes the zero-valued position eigenstate, $\ket{0}_q$. This poses a serious issue since finite-energy states prepared in practice typically have non-zero support on $\ket{0}_q.$ One can hope that this issue is resolved by an appropriate choice of regularization to obtain a suitable finite-energy description of the code. In fact, we will find that this issue is not resolved by any choice of finite-energy regularization (see Sec.~\ref{sec:Pathology}). We now study a few elegant mathematical aspects of the ideal code that are still of interest (they will also be useful for later sections in this paper) before we dive into the code pathology.

\subsection{Mathematical aspects of the code}

We now discuss some of the mathematical properties of the LGC. We first make a connection to the previously studied eigenvalue problem of the squeezing operator. Then, we describe the alternative set of conjugate coordinates in which the LGC becomes the GKP code. This machinery is used later in the paper when we discuss regularizing the codewords.

\subsubsection{Eigenstates of the squeezing operator}

We now briefly review the solutions to the squeezing operator eigenvalue problem presented in Ref.~\cite{Lo_SqzEigen_1990} and make the connection to our constructed LGC codewords, which are a special case of the general solution.

We are interested in the eigenvalue equation of  squeezing operator, for generic values,
\begin{align}
    \hat{S}(\zeta)\ket{\psi}=e^{i\lambda(\zeta)}\ket{\psi}.
\end{align}
 Since the squeezing operator has a common set of eigenstates with its generator $(\zeta a^2-\zeta^* a^{\dagger 2})/2$, we consider the eigenvalue equation

\begin{align}
    \frac{1}{2}(\zeta a^2-\zeta^* a^{\dagger 2})\ket{\psi}=i\lambda(\zeta)\ket{\psi}
\end{align}
Transforming to the Bargmann representation \cite{Bargmann_OriginalRepPaper_1961,Vourdas_AnalyticRep_2006}, where
\begin{align}
    a\mapsto \frac{\partial}{\partial z},\, a^\dagger\mapsto z,\,\ket{\psi}\mapsto  e^{|z|^2/2}\langle z^*|\psi\rangle=e^{|z|^2/2}\bra{0}\hat{D}(-z^*)\ket{\psi}\equiv F_\psi(z),
\end{align}
allows us to rewrite the eigenvalue equation as
\begin{align}
    \frac{1}{2}\left(\zeta \frac{d^2}{dz^2}-\zeta^* z^2\right)F_{\psi}(z)=i\lambda(\zeta)F_{\psi}(z).
\end{align}
By defining a rescaled variable $\tilde{\zeta}=z\sqrt{2\zeta^*/|\zeta|},$ we arrive at
\begin{align}
    \left(\frac{d^2}{d \tilde{\zeta}^2}-i\tilde{\lambda}-\frac{\tilde{\zeta}^2}{4}\right)F_\psi(\tilde{\zeta})=0,
\end{align}
where $\tilde{\lambda}=\lambda(\zeta)/|\zeta|.$ In this form, the eigenvalue problem is an instance of the Weber equation. The case of our Weber equation admits solutions in the form
\begin{align}\label{eq:EigenfuncSol}
 F_{i\tilde{\lambda}}(\tilde{\zeta}) = C_1 D_{-i\tilde{\lambda}-1/2}(\tilde{\zeta}) + C_2 D_{i\tilde{\lambda}-1/2}(\pm i\tilde{\zeta}),\end{align}
 where $D_\nu(z)$ are the parabolic cylinder functions and $C_{1/2}$ are constants depending on the boundary conditions of the differential equation. The standard expansion is
\begin{equation}
    D_\nu(\tilde{\zeta}) = 2^{\nu/2} e^{-\tilde{\zeta}^2/4} \left[\frac{\sqrt{\pi}}{\Gamma\left(\frac{1-\nu}{2}\right)} {_1F_1}\left(-\frac{\nu}{2}; \frac{1}{2}; \frac{\tilde{\zeta}^2}{2}\right)-\frac{\sqrt{2\pi}\,\tilde{\zeta}}{\Gamma\left(-\frac{\nu}{2}\right)}{_1F_1}\left(\frac{1-\nu}{2};\frac{3}{2};\frac{\tilde{\zeta}^2}{2}\right)\right].
\end{equation}
where  ${_1F_1}(a; c; x)$ is the confluent hypergeometric function and $\Gamma(x)$ is the gamma function. Here, the solution in Eq.~\eqref{eq:EigenfuncSol} can admit $\pm i\zeta$ solution in the second term based on the boundary conditions imposed. Restricting to the case of real squeezing for simplicity, the continuum (unnormalizable) squeezing eigenstate in the position basis can be expressed as\footnote{The result is the same for general complex squeezing with appropriately rotated quadratures and their eigenstates.}
\begin{align}\label{eq:SqzEigenstate}
    |\lambda,\pm,r\rangle=\frac{1}{\sqrt{2\pi r}}\int_{0}^\infty \, dq \,\frac{e^{i(\lambda/r ) \log q}}{\sqrt{q}}\ket{\pm q}_q.
\end{align}
Note that squeezing operator cannot take states with position support on $(0,\infty)$ to states with position support on $(-\infty,0)$ and vice versa.

We now restrict ourselves to the even parity $+1$ eigenspace of $\hat{S}(r)$ and use Eq.~\eqref{eq:SqzEigenstate} to construct a basis for this subspace
\begin{align}
    |\psi_{m,e}^{(+1)}\rangle:=\frac{1}{\sqrt{2}}\left(|2\pi m,+,r\rangle+|2\pi m,-,r\rangle\right)=\frac{1}{\sqrt{4\pi r}}\int_{0}^\infty dq\,\frac{e^{i(2\pi m / r) \log q}}{\sqrt{q}}\left(|q\rangle_q+|-q\rangle_q\right).
\end{align}
Finally, we recover the LGC qubit codewords as
\begin{align}
    \ket{\bar{j}}=\sqrt{\frac{4\pi}{r}}\sum_{m\in\mathbb{Z}}(-1)^{mj}|\psi_{m,e}^{(+1)}\rangle 
\end{align}
with $j=0,1.$ This result confirms that the logarithmically spaced discrete codewords inherently sample the continuous-spectrum eigenfunctions of the squeezing generator at uniform intervals of $\Delta\tilde{\lambda} = 2\pi/r$.

\subsubsection{Transformed conjugate coordinates}\label{sec:TCC}
 Previously, we noted that the LGC is a GKP code in a transformed set of coordinates. We now examine these transformed set of coordinates and in the following sections, we use this set of transformed coordinates to properly regularize the LGC and obtain a suitable finite-energy description of the code.

Let us begin with the remark that here we are strictly working on the domain $q\in\mathbb{R}\setminus\{0\}.$ Let $\hat{u}\equiv \log|\hat{q}| $ and $\hat{v}=(\hat{q}\hat{p}+\hat{p}\hat{q})/2.$ Then,
\begin{align}
    [\hat{u},\hat{v}]=\frac{1}{2}([\log|\hat{q}|,\hat{p}]\hat{q} + \hat{q}[\log|\hat{q}|,\hat{p}])=\frac{1}{2}(i\hat{q}^{-1}\hat{q}+i\hat{q}\hat{q}^{-1})=i,
\end{align}
where we used the identity $[f(\hat{q}),\hat{p}]=idf/d\hat{q}.$ This commutation relation holds for $q\in(0,\infty)$ and $q\in(-\infty,0)$. In the domain of interest, $\hat{u}$ and $\hat{v}$ are canonically conjugate and can support the operators of a harmonic oscillator in this space. Taking the $q$-wavefunction to $u$-space is done by the rule $\widetilde{\psi}(u)=e^{u/2}\psi(e^u),$ whereas reverting from $u$-space to $q$-space is done by the rule $\psi(q)=\widetilde{\psi}(\log|q|)/\sqrt{|q|}$ and accounting for both parities. The codeword wavefunctions become
\begin{align}
    \widetilde{\psi}_{\bar{j}}(u)&\propto e^{u/2}\sum_{k\in\mathbb{Z}} e^{(k+j/d)r/2}\delta(e^{u}-e^{(k+j/d)r}).
\end{align}
Using $\delta(e^{u}-e^{(k+j/d)r})=\delta(u-(k+j/d)r)/e^{(k+j/d)r},$ when $u=(k+j/d)r$, the prefactor becomes $1$ and
\begin{align}
    \widetilde{\psi}_{\bar{j}}(u)=\sum_{k\in\mathbb{Z}}\delta(u-(k+j/d)r).
\end{align}
In the $(\hat{u},\hat{v})$ coordinates, the LGC is simply a GKP code. Real-valued squeezing here results in shifts in the $\hat{u}$ quadrature and $|\hat{q}|^{i\tau}$ yields shifts in the $\hat{v}$ quadrature. Concretely, the stabilizers in this representation become
\begin{align}
    S_{\bar{X}}=e^{ir\hat{v}}\qquad\text{and}\qquad S_{\bar{Z}}=e^{i(2\pi d/r)\hat{u}}.
\end{align}
In light of this correspondence, we may now express all the GKP logical gates in $(\hat{u},\hat{v})$ then transform back to $(\q,\p)$, which yields the LGC logical gates. This is how we obtained the Clifford and non-Clifford gates defined earlier.

\subsection{Finite-energy regularization}
\begin{figure}[t]
\centering
\includegraphics[scale=1,trim={0cm 0cm 0cm 0cm}]{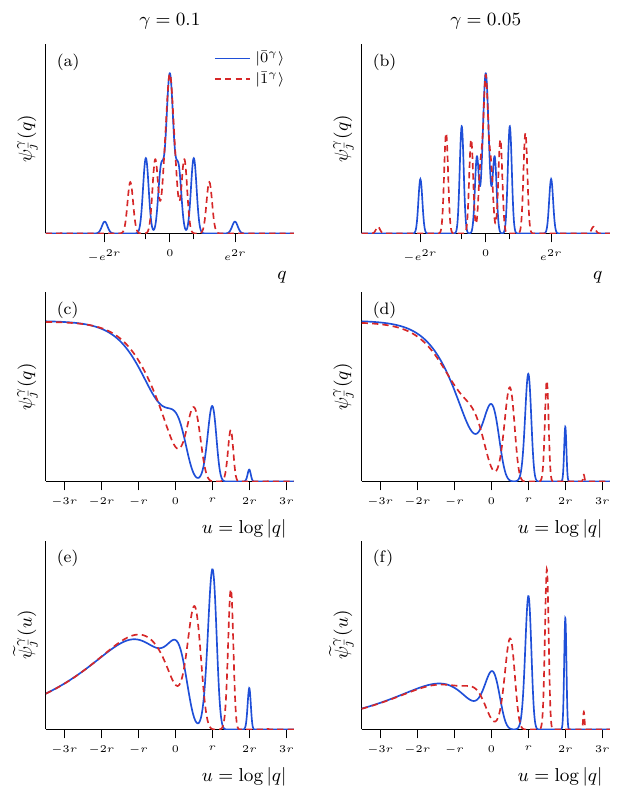}
\caption{\label{fig:LGC_FockDamped_Codewords} {Wavefunctions of the finite-energy logarithmic grid code states with code squeezing $r=1$ for different $\gamma$ values.}}
\end{figure}
Thus far, we relied on an infinite-energy description of codewords using unnormalizable states. We now regularize the codewords using the usual Fock-damping (envelope) operator \begin{align}
    E(\gamma)=e^{-\gamma \adag\aop}.
\end{align}
This regularizing operator is widely employed to obtain a finite-energy description of GKP codes \cite{Gottesman_EncodingQubitOsc_2001,Royer_StabFEGKP_2020},
which damps the contribution of Fock state $\ket{l}$ with a factor $e^{-\gamma l}$ such that higher Fock-state contributions become smaller. We make use of the Mehler kernel \cite{Mehler_OriginalPaper_1866,Royer_StabFEGKP_2020}
\begin{align}\label{eq:MehlerKernel}
    K_\gamma(q,q')=\langle q |e^{-\gamma \adag\aop}|q'\rangle=\frac{1}{\sqrt{\pi(1-e^{-2\gamma})}}\exp\left( -\frac{\coth \gamma}{2}(q-q'\text{sech}\gamma)^2-\frac{\tanh \gamma}{2}q'^2\right)
\end{align}
to find the finite-energy codewords (see App.~\ref{app:Regularization} for details)
\begin{align}
    \ket{\bar{j}^\gamma}=E(\gamma)\ket{\bar{j}}/\mathcal{N}_{\bar{j}}^\gamma=\int\, dq\,\psi_{\bar{j}}^\gamma(q)\ket{q}_q/\mathcal{N}_{\bar{j}}^\gamma,
\end{align}
where
\begin{align}
    \psi_{\bar{j}}^\gamma(q)&=\int \, dq' K_\gamma(q,q') \psi_{\bar{j}}(q') =\sum_{k\in\mathbb{Z}}\sqrt{e^{(k+j/2)r}}\left(K_\gamma(q,e^{(k+j/2)r})+K_\gamma(q,-e^{(k+j/2)r})\right)\nonumber\\&=\frac{1}{ \sqrt{\pi(1-e^{-2\gamma})}}\sum_{k\in\mathbb{Z}}\mathcal{V}_{k}^{(j)}\left(\mathcal{G}(q;\mu_k^{(j)},\tanh\gamma)+\mathcal{G}(q;-\mu_k^{(j)},\tanh\gamma)\right)
\end{align}
and $\mathcal{N}_{\bar{j}}^\gamma$ is a normalization constant. Here, $\mathcal{G}(x;\mu,\sigma^2)=\exp(-(x-\mu)^2/(2\sigma^2))$ is a Gaussian function of $x$ centered at $\mu$ with a variance of $\sigma^2$, $\mu_k^{(j)}=e^{(k+j/2)r}\text{sech}\gamma$ is the distance from the origin of the $k$th pair of peaks and $\mathcal{V}_k^{(j)}=e^{(k+j/2)r/2}\exp(-\frac{1}{2}\tanh\gamma\, e^{(2k+j)r})$ is the envelope term setting the height of the $k$th pair of peaks.
In Fig.~\ref{fig:LGC_FockDamped_Codewords}, we show the wavefunction of the finite-energy LGC codewords for $\gamma=0.1$ and $\gamma=0.05$ for a code squeezing of $r=1$. One immediate feature present in the finite-energy codewords that is absent in the ideal infinite-energy codewords is the central peak at the origin (there is no Dirac delta at the origin in either infinite-energy codeword). The central finite-width peak is actually a combination of all sub-Planck peaks in the infinite-energy case replaced with a peak of a finite width. This is also seen as one wide peak in the $\hat{u}$-representation wavefunction. The overlap of the two finite-energy codewords as a function of $\gamma$ is shown in Fig.~\ref{fig:FE_Codeword_Overlap}, where we observe that the codewords possess substantial overlap even for relatively small $\gamma$ values: at $\gamma=10^{-2}$, corresponding to $\bar{n}\approx 50$, we find $|\langle \bar{0}^\gamma|\bar{1}^\gamma\rangle|\approx0.17$ for $r=1$ and $\approx0.08$ for $r=2$. Unlike the finite-energy GKP codeword overlap, which decays exponentially in $1/\tanh\gamma$ \cite{Gottesman_EncodingQubitOsc_2001,Royer_StabFEGKP_2020}, the LGC overlap decays only algebraically, approximately as $17\gamma/r$ for $\gamma\lesssim10^{-2}$.

\subsection{Pathology of the LGC}\label{sec:Pathology}

In this section, we discuss the pathology of the LGC: some of its logical operators can map finite-energy states to infinite-energy states. Specifically, the class of logical operators of the form $|\q|^{i\tau}$ for some nonzero $\tau$ maps some finite-energy states to infinite-energy states.

We begin with a simple illustration of the deeper issue by proving that the operator $|\q|^{i\tau}$ for any nonzero $\tau$ maps the vacuum state, $\ket{0}$, and more generally, any finite-energy states whose position wavefunction has the property $\psi(0)\neq0$, to an infinite-energy state. We first prove a useful lemma that we need to formally prove the earlier statement.
\\

\noindent \textbf{Lemma 1.} Let $\psi(q)$ be a real wavefunction and let $\chi(q)=e^{i\theta(q)}\psi(q)$. Then
\begin{align}
    \langle \p^2 \rangle_\chi= \langle\p^2\rangle_\psi + \int_{-\infty}^{\infty}\,dq \left(\frac{d}{dq}\theta(q)\right)^2\psi(q)^2 \qquad \text{and} \qquad\langle\q^2\rangle_\chi=\langle\q^2\rangle_\psi.
\end{align}

\noindent \textit{Proof.} Differentiating $\chi(q)$, we get
\begin{align}
    \frac{d}{dq}\chi(q)=e^{i\theta(q)}\left[\frac{d}{dq}\psi(q)+i \frac{d}{dq}\theta(q) \psi(q)\right].
\end{align}
Since $\psi(q)$, $d \psi(q)/dq$ and $\theta(q)$ are real, we have
\begin{align}
    \left|\frac{d}{dq}\chi(q)\right|^2= \left(\frac{d}{dq}\psi(q)\right)^2+ \left(\frac{d}{dq}\theta(q)\right)^2 \psi(q)^2,
\end{align}
with no cross terms. Integrating over $q$ yields the expression for $\langle \p^2\rangle_\chi.$ The second expression holds straightforwardly as $|\chi(q)|^2=|\psi(q)|^2$. \qed
\\

\noindent \textbf{Proposition 1.} Let $\tau\neq0$. Then, the operator $|\q|^{i\tau}$ maps the vacuum state, $\ket{0}$, and more generally, any finite-energy state whose wavefunction satisfies $\psi(0)\neq0$, to an infinite-energy state.

\noindent \textit{Proof.} Express $|\q|^{i\tau}=e^{i\tau \log|\q|}$, so that $\theta(q)=\tau \log|q|$ and $d\theta(q)/dq=\tau/q$. For the vacuum state, $\psi_{\ket{0}}(q)=e^{-q^2/2}/(\pi^{1/4})$, where Lemma 1 gives
\begin{align}
    \langle \p^2\rangle_{\chi}=\frac{1}{2}+\frac{\tau^2}{\sqrt{\pi}}\int_{-\infty}^{\infty} \,dq \frac{e^{-q^2}}{q^2},
\end{align}
where the second term diverges as the integrand behaves as $1/q^2$ near $q=0$ and $\int_{-\delta}^{\delta} dq/q^2$ diverges. Furthermore, for a general finite-energy state, $\psi(q)$ is continuous. If $\psi(0)\neq0$, then, since $\psi(q)$ is continuous, there exists a $\delta>0$ such that
\begin{align}
    |\psi(q)-\psi(0)|<\frac{1}{2}|\psi(0)| \text{ for }|q|<\delta.
\end{align}
Then, the reverse triangle inequality yields
\begin{align}
    |\psi(q)|\geq |\psi(0)|-|\psi(q)-\psi(0)|>\frac{1}{2} |\psi(0)|.
\end{align}
Squaring the last expression gives $|\psi(q)|^2 > |\psi(0)|^2/4$ on some interval $|q|<\delta$. For a real wavefunction, the term added to $\langle\p^2\rangle_\psi$ by Lemma 1 is bounded below by
\begin{align}
    \frac{1}{4}\tau^2 \psi(0)^2 \int_{-\delta}^\delta  \, dq \frac{1}{q^2},
\end{align}
which diverges. For a complex wavefunction, we use $|a+b|^2\geq\frac{1}{2}|b|^2-|a|^2$ with $a=\psi'$ and $b=i\theta'\psi$, which gives $\langle\p^2\rangle_\chi=\int dq\,|\chi'|^2\geq \frac{1}{2}\int dq\,\theta'^2|\psi|^2-\langle\p^2\rangle_\psi\geq\frac{\tau^2}{8}|\psi(0)|^2\int_{-\delta}^{\delta}\frac{dq}{q^2}-\langle\p^2\rangle_\psi$, which diverges as well. \qed

Several comments are in order with the pathology being formally proven. First, Proposition 1 applies directly to the Fock-damped LGC codewords of Sec.~II~C, whose wavefunctions have a central peak with $\psi^\gamma_{\bar{j}}(0)\neq0$. Second, a legitimate question arises and that is: what if $\psi(0)=0$? Does that resolve the pathology? In that case, it turns out that the energy $\langle\adag\aop\rangle_\chi=\frac{1}{2}\langle \p^2+ \q^2\rangle_\chi -\frac{1}{2}$ no longer diverges, but the next higher-order moment, $\langle \p^4\rangle_\chi$, diverges. More generally, the physically realizable finite-energy states are known as Schwartz states--- the set of states with bounded finite moments of all orders $\mathcal{S}=\{\ket{\psi}: |\bra{\psi}(\adag\aop)^p\ket{\psi}|<\infty\,,\forall p\in\mathbb{N}\},$ and the subset of unitaries over the Hilbert space, $\mathcal{U}(\mathcal{H})$, that map Schwartz states to Schwartz states are Schwartz unitaries, $\mathcal{U}(\mathcal{S})=\{U\in\mathcal{U}(\mathcal{H}):\forall \ket{\psi}\in\mathcal{S}, U\ket{\psi}\in \mathcal{S}\}$ \cite{Hall_QTforMath_2013,Arzani_EffectiveDesc_2025}. Proposition 1 shows that $|\q|^{i\tau}$ is not a Schwartz unitary, since the vacuum is a Schwartz state whose image is not. Moreover, if $\psi$ vanishes at $q=0$ only to some finite order, a higher-order moment of $|\q|^{i\tau}\ket{\psi}$ still diverges; only wavefunctions that vanish to all orders at $q=0$ escape the divergence.

Regularizations defined directly in the $(\hat{u},\hat{v})$ coordinates, e.g. $E_{(u,v)}(\gamma)=\exp[-\gamma(\hat{u}^2+\hat{v}^2-1)/2]$, produce codewords whose wavefunctions vanish to all orders as $q\to0$. On such states, $|\q|^{i\tau}$ keeps all moments finite, but only because they lie in the subspace of states that vanish to all orders at the origin. Physical noise does not preserve this subspace: photon loss, displacements, dephasing and Fock damping itself generically produce $\psi(0)\neq0$. The logical and correction operators therefore fail on exactly the states that error correction must handle. In addition, the energy of such codewords grows as $e^{2s^2}$ with the width $s$ of the envelope in $\hat{u}$ (for an envelope of variance $s^2$ and peaks of width $\Delta$ in $u$, $\bar{n}\gtrsim e^{2s^2}/(\sqrt{2}\Delta)$, compared with $\bar{n}\propto s^2$ for a GKP envelope of the same width). The pathology is thus a property of the code's operators, not of a particular choice of regularization.

\subsection{No-go for constructing an embedding of the Pauli group only using squeezing operators}\label{sec:NoGoEmbedding}
The construction of a finite-dimensional logical subspace relies on embedding a discrete Pauli algebra into the continuous operator algebra. The GKP codes achieve this using displacement operators, which are elements of the Weyl-Heisenberg group \cite{Gottesman_EncodingQubitOsc_2001}. A natural question arises as to whether a similar construction can be realized only using squeezing operators without relying on other operators such as the $\log |\hat{q}|$ operator we introduced to construct the LGC. In this section, we show that such a construction, in which the Pauli relations hold as operator identities on the full Hilbert space (as they do for the displacement operators of the GKP code), is prohibited; the underlying reason is the semisimplicity of $\mathfrak{su}(1,1)$.

Squeezing operations are generated by the $\mathfrak{su}(1,1)$ Lie algebra, which is isomorphic to $\mathfrak{sl}(2, \mathbb{R})$ and $\mathfrak{so}(2,1)$. Its standard generators $\{K_0, K_1, K_2\}$ obey the commutation relations:
\begin{equation}
    [K_1, K_2] = -iK_0, \quad [K_2, K_0] = iK_1, \quad [K_0, K_1] = iK_2.
\end{equation}
In our case, these generators are represented by
\begin{align}
&K_0 = \frac{1}{2}\left(\adag\aop + \frac{1}{2}\right),   \qquad K_1 = \frac{1}{4}(\hat{a}^{\dagger 2} + \hat{a}^2),\qquad K_2 = -\frac{i}{4}(\hat{a}^{\dagger 2} - \hat{a}^2).
\end{align}
Unlike the Weyl-Heisenberg algebra, $\mathfrak{su}(1,1)$ is a finite-dimensional semisimple Lie algebra. By definition, a semisimple Lie algebra contains no non-zero abelian ideals, and therefore its center is entirely trivial \cite{Gilmore_LieGroupsLieAlgebras_2006}. The commutator of two elements of $\mathfrak{su}(1,1)$ is again an element of $\mathfrak{su}(1,1)$ and, unless it vanishes, it is never a nonzero multiple of the identity. As a result, the composition of two squeezing operators $\hat{S}(\xi_1)$ and $\hat{S}(\xi_2)$ yields a rotation along with a scalar phase (all generated by $K_0$) followed by another squeeze \cite{Martinez_BCH_SURelations_2020}:
\begin{equation}
    \hat{S}(\xi_1)\hat{S}(\xi_2) \propto \hat{S}(\xi_3)\hat{R}(\theta).
\end{equation}
The absence of a central extension means one cannot isolate a scalar phase factor to satisfy the $\bar{X}\bar{Z} = -\bar{Z}\bar{X}$ condition while closing the group, i.e. it is not possible to find $\zeta_X,\,\zeta_Z \in \mathbb{C}$ such that $\hat{S}(\zeta_X)\hat{S}(\zeta_Z)=-\hat{S}(\zeta_Z)\hat{S}(\zeta_X)$. Some care is needed in making this statement precise, because the squeezing operators act on the Hilbert space through the metaplectic representation, the double cover of $SU(1,1)\cong SL(2,\mathbb{R})$ \cite{Folland_HarmonicAnalysisPhaseSpace_1989}. In App.~\ref{app:SU_proof}, we prove directly that no two squeezing operators anticommute on the oscillator Hilbert space (Proposition 2).
\\

Given that no two squeezing operators anticommute, no two squeezing operators can play the roles of $\bar{X}$ and $\bar{Z}$. Thus, to construct an encoding where a discretely-valued set of squeezing operators play the role of a qubit (or qudit) Pauli operator, it is necessary to use an operator outside this group, such as the (problematic) $|\q|^{i\tau}$ generated by the $\log|\q|$ operator.

\section{Inverse Hyperbolic Grid Code}\label{sec:IHGC}
Given the pathology with the LGC and the fact that it is not possible to encode a qubit strictly using squeezing operators, it might seem that it is not possible to formulate a well-behaved squeezing-invariant code. First, let us recall the essence of the LGC that is summarized in two key ideas: 1) constructing a squeezing-invariant code with the squeezing operator as a stabilizer and 2) the LGC is a GKP code in a transformed set of quadrature variables. We now find an alternative code that asymptotically recovers the squeezing invariance by deforming the squeezing generator and finding its appropriate conjugate coordinate that satisfies the necessary commutation relation.

\subsection{Code definition}
We recall the generator of real squeezing, $\hat{v}=\{\hat{q},\hat{p}\}/2.$ We now define its deformation with a renormalization parameter $\varepsilon$,
\begin{align}
    \hat{v}_\varepsilon:=\frac{1}{2}\{\hat{g}_\varepsilon,\hat{p}\},\qquad\hat{g}_{\varepsilon}:=\sqrt{\hat{q}^2+\varepsilon^2},
\end{align}
where $\varepsilon>0$ is a real constant. Next, we require its conjugate coordinate, $\hat{u}_{\varepsilon}$, to satisfy
\begin{align}
    [\hat{u}_\varepsilon,\hat{v}_{\varepsilon}]=i
\end{align}
everywhere in the Hilbert space. We set \begin{align}
    \ueps:= \text{arcsinh}(\q/\varepsilon),
\end{align}
which yields $[\ueps,\p]=i d\, \text{arcsinh}(\q /\varepsilon)/d\q=i/\sqrt{\q^2 +\varepsilon^2}=i\hat{g}^{-1}_\varepsilon,$ and this derivative is well defined for all values $q\in\mathbb{R}.$ Then, the commutation relation $[\ueps,\veps]=i(\hat{g}^{-1}_\varepsilon\hat{g}_\varepsilon+\hat{g}_\varepsilon\hat{g}_\varepsilon^{-1})/2=i$ holds everywhere, unlike the $(\uop,\vop)$ LGC case that excluded $q=0.$ Note that as $\varepsilon \rightarrow 0$, $\hat{g}_\varepsilon\to|\q|$ and hence $\hat{v}_\varepsilon \rightarrow \frac{1}{2}\{|\q|,\p\}$, which coincides with $\hat{v}$ on $q>0$ and with $-\hat{v}$ on $q<0$; indeed, $\hat{v}_\varepsilon$ is odd under parity for every $\varepsilon$, whereas $\hat{v}$ is even. Consequently, the physical squeezing operator $\hat{S}(\eta)=e^{i\eta\hat{v}}$ maps the $\hat{u}_\varepsilon$ eigenstate at $u_\varepsilon$ to the one at
\begin{align}\label{eq:feta}
    f_\eta(u_\varepsilon)=\text{arcsinh}\left(e^{-\eta}\sinh u_\varepsilon\right),
\end{align}
which tends to a shift by $-\eta$ ($+\eta$) for $u_\varepsilon\gg1$ ($u_\varepsilon\ll-1$), i.e., for $|q|\gg\varepsilon$. Moreover, $|f_\eta(u)-u|\leq|\eta|$ for all $u$, with $u=0$ the only fixed point. Since shifts by $+r$ and $-r$ both leave each codeword comb invariant, $\hat{S}(r)$ is an asymptotic stabilizer and $\hat{S}(r/2)$ an asymptotic logical $\bar{X}$ of the qubit code defined below; here, ``asymptotic'' refers to the region $|q|\gg\varepsilon$. (For qudits with $d>2$, $\hat{S}(r/d)$ maps the two half-lines to different codewords, and only $e^{ir\hat{v}_\varepsilon/d}$ acts as $\bar{X}$.) Thus, with this new pair of coordinates, we remedy the domain pathology of the LGC, which necessarily excludes $q=0$, at the cost of trading exact squeezing invariance for invariance in the region $|q|\gg\varepsilon$. This trade-off is unavoidable for any globally defined coordinate: exact invariance requires $[f(\q),\hat{v}]=i$, i.e., $f'(q)=1/q$, which is singular at $q=0$, whereas a smooth monotonic bijection has $f'>0$ everywhere and its conjugate $\frac{1}{2}\{1/f'(\q),\p\}$ cannot reproduce the sign change of $q$. We can now proceed to define the code space stabilizers and logical Paulis as
\begin{align}
	&S_{\bar{X}}=e^{ir\hat{v}_\varepsilon},\qquad S_{\bar{Z}}=e^{i(2\pi d /r)\hat{u}_\varepsilon},\qquad  {\bar{X}=e^{ir\hat{v}_{\varepsilon}/d}\qquad \text{and} \qquad \bar{Z}=e^{i(2\pi/r)\hat{u}_{\varepsilon}}},
\end{align}
where $d$ is the dimension of the code. Then, we can easily deduce the Clifford generators and non-Clifford gates using the known GKP operators in the $(\hat{u}_\varepsilon,\hat{v}_\varepsilon)$ representation then mapping them back to $(\hat{q},\hat{p}).$ We refer to this code as the inverse hyperbolic grid code (IHGC) as the linear GKP lattice structure is recovered by means of an inverse hyperbolic function, $\text{arcsinh}(x)$. Since $q\mapsto u_\varepsilon$ is a smooth bijection of the real line, the change of representation in Eq.~\eqref{eq:IHGCmap} below is a (non-Gaussian) unitary $\hat{W}_\varepsilon$ on $L^2(\mathbb{R})$. The IHGC is therefore the image under $\hat{W}_\varepsilon$ of a rectangular GKP code, and its performance under a noise channel $\mathcal{N}$ equals that of the GKP code under $\hat{W}_\varepsilon^\dagger\mathcal{N}\hat{W}_\varepsilon$; the prescription consists of choosing $\hat{W}_\varepsilon$ such that squeezing is mapped onto approximately a displacement. 
\begin{figure}[t]
\centering
\includegraphics[scale=1,trim={0cm 0cm 0cm 0cm}]{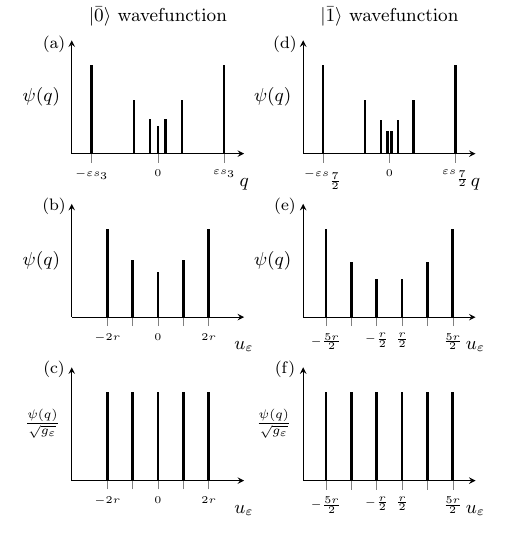}
\caption{\label{fig:IHGCCodewordsWaveFunc} {Inverse hyperbolic codewords  wavefunctions in $\hat{q}$ and $\hat{u}_{\varepsilon}$ representations.}}
\end{figure}

The $\hat{u}_\varepsilon$ codeword wavefunction can be written as
\begin{align}
    \widetilde{\psi}_{j}(u_\varepsilon)= \sum_{k\in\mathbb{Z}}\delta(u_\varepsilon-(k+j/d)r),
\end{align}
where $j=0,1,\dots,d-1.$ Then, the $\hat{u}_{\varepsilon}$ wavefunction can be mapped to the $\hat{q}$ wavefunction using the rule
\begin{align}\label{eq:IHGCmap}
    \psi(q)=\frac{\widetilde{\psi}(\text{arcsinh}(q/\varepsilon))}{(q^2+\varepsilon^2)^{1/4}}\longleftrightarrow \widetilde{\psi}(u_\varepsilon)=\sqrt{\varepsilon\cosh(u_\varepsilon)}\psi(\varepsilon\sinh(u_\varepsilon)).
\end{align}
Thus, we can express the codewords in the $\hat{q}$ representation as
\begin{align}
\ket{\bar{j}}=\sum_{k\in\mathbb{Z}}(q_{k,j}^2 + \varepsilon^2)^{1/4}\ket{q_{k,j}}_q,\qquad  q_{k,j}=\varepsilon \sinh((k+j/d)r).
\end{align}
First, we note that $\ket{\bar{0}}$ has a peak at $q=0$ as no state avoids the origin in this code. Second, since $\sinh(x)$ is an odd bijection of $\mathbb{R}$, a single comb of position eigenstates covers both signs of $q$ rather than needing explicit $\pm$ in the position eigenstate definitions of the codewords as in the LGC. Interestingly, the peaks with $k\rightarrow -\infty$ move towards $q\rightarrow -\infty$ rather than accumulating near the origin, which removes the issue of the infinite number of unresolvable sub-Planck peaks in the LGC. Furthermore, for $|q_{k,j}|\gg \varepsilon$, we note that $(q_{k,j}^2 +\varepsilon^2)^{1/4}\approx |q_{k,j}|^{1/2}$ and $q_{k,j}\approx\text{sgn}(k+j/d)\,(\varepsilon/2)\, e^{|k+j/d|r}$. Thus, for $|q|\gg\varepsilon$, the LGC codeword peaks are recovered up to an overall rescaling by $\varepsilon/2$ (a shift of the $\hat{u}$ lattice), consistent with the discussion above. Figure~\ref{fig:IHGCCodewordsWaveFunc} shows the codeword wavefunctions for a qubit encoding in the $\hat{q}$- and $\hat{u}$-representations.
\begin{figure}[t]
\centering
\includegraphics[scale=1,trim={0cm 0cm 0cm 0cm}]{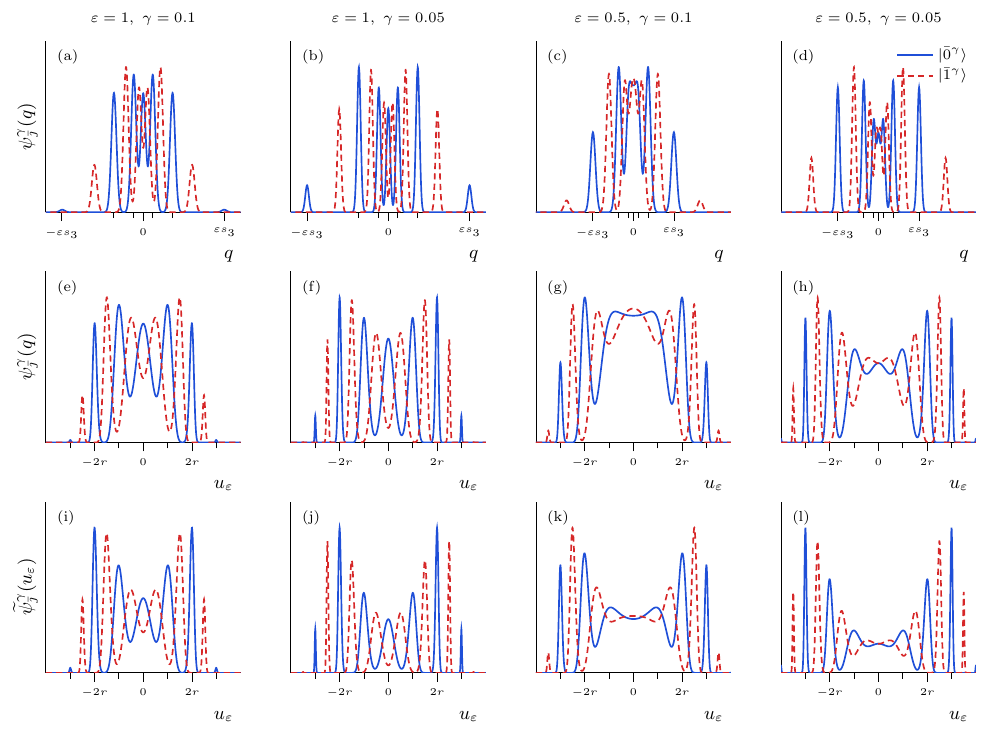}
\caption{\label{fig:IHGC_FockDamped_Codewords} {Wavefunctions of the finite-energy inverse hyperbolic grid code states with code squeezing $r=1$ for different $\varepsilon$ and $\gamma$ values.}}
\end{figure}

The IHGC qubit logical operators also follow from the GKP code \cite{Gottesman_EncodingQubitOsc_2001}. Explicitly, for the qubit ($d=2$) with general $r$, we have the logical Paulis $\bar{Z}=e^{i(2\pi/r)\hat{u}_\varepsilon}$ and $\bar{X}=e^{ir\hat{v}_\varepsilon/2}$ and the generators of the Clifford group,
\begin{align}
    \bar{H}=\exp\left\{\frac{i\pi}{4}\left[\frac{4\pi}{r^2}\hat{u}_\varepsilon^2+\frac{r^2}{4\pi}\hat{v}_\varepsilon^2-1\right]\right\} \qquad \text{and}\qquad \bar{P}=e^{i2\pi\hat{u}_\varepsilon^2/r^2},
\end{align}
and for a non-Clifford gate, the T gate is
\begin{align}
    \bar{T}=e^{i 4\pi\hat{u}_\varepsilon^4/r^4}.
\end{align}
While these gates, when expressed in their $(\q,\p)$ form, are highly non-trivial, they are in principle realizable to any target precision with universal control over the oscillator Hilbert space \cite{Lloyd_QCCV_1999,Eickbusch_FastUnivControl_2022,Arzani_EffectiveDesc_2025}. We expect the required circuits to be deep, and we do not attempt an explicit construction or an analysis of gate fidelities on finite-energy codewords here.

\subsection{Finite-energy regularization}

\begin{figure}[t]
\centering
\includegraphics[scale=1,trim={0cm 0cm 0cm 0cm}]{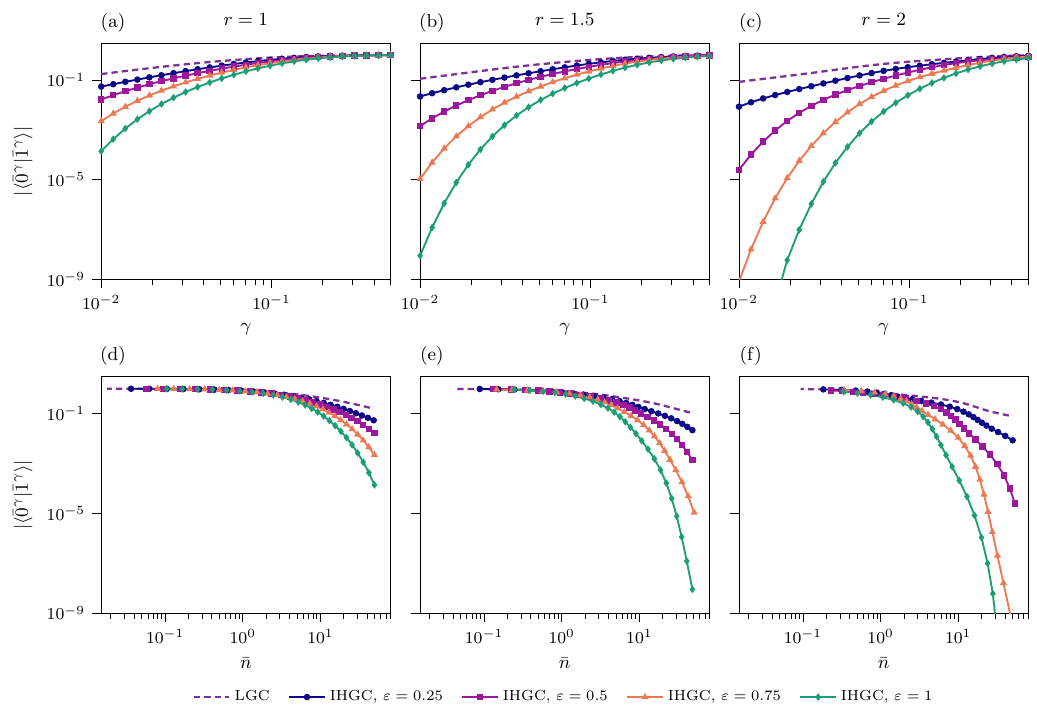}
\caption{\label{fig:FE_Codeword_Overlap} {Finite-energy codeword overlap as a function of energy for the logarithmic and inverse hyperbolic grid codes.}}
\end{figure}

We now regularize the infinite-energy codewords. Similarly to the LGC, we employ the Fock-damping operator, $E(\gamma)=e^{-\gamma\adag\aop}$ to obtain (see App.~\ref{app:Regularization} for details)
\begin{align}
    \ket{\bar{j}^\gamma}=E(\gamma)\ket{\bar{j}}/\mathcal{N}_{\bar{j}}^\gamma=\int\, dq\,\psi_{\bar{j}}^\gamma(q)\ket{q}_q/\mathcal{N}_{\bar{j}}^\gamma,
\end{align}
where
\begin{align}
    \psi_{\bar{j}}^\gamma(q)=\frac{1}{\sqrt{\pi(1-e^{-2\gamma})}}\sum_{k\in\mathbb{Z}}\mathcal{V}_{k}^{(j)}\mathcal{G}(q;\mu_k^{(j)},\tanh \gamma)
\end{align}
and $\mathcal{N}_{\bar{j}}^\gamma$ is a normalization constant. Here, $\mathcal{G}(x;\mu,\sigma^2)=\exp(-(x-\mu)^2/(2\sigma^2))$ is a Gaussian function of $x$ centered at $\mu$ with a variance of $\sigma^2$, $\mu_{k}^{(j)}=q_{k,j}\text{sech}\gamma$ is the center of the $k$th peak and $\mathcal{V}_k^{(j)}=(q_{k,j}^2 +\varepsilon^2)^{1/4}\exp(-\tanh\gamma\, q_{k,j}^2/2)$ is its height. In Fig.~\ref{fig:IHGC_FockDamped_Codewords}, we plot the qubit encoding $\q$- and $\hat{u}_{\varepsilon}$-representation wavefunctions for different renormalizations, $\varepsilon$, and regularizations, $\gamma$. The overall shape of the wavefunction strikingly resembles a chirped GKP state---as if we had taken a comb of Gaussian peaks and overlayed a bimodal envelope. Note that for larger $\varepsilon$ values, such as $\varepsilon=1$, the issue of the overlap between the two codewords significantly diminishes. Figure~\ref{fig:FE_Codeword_Overlap} exhibits the codeword overlap as a function of the code squeezing $r$, regularization parameter $\gamma$ (and its associated average photon number $\bar{n}$) and renormalization parameter $\varepsilon$. Remarkably, in addition to the reduction of overlap as $\gamma$ decreases, we find larger $\varepsilon$ and $r$ to substantially reduce codeword overlap. This is very much unlike the LGC codewords overlap (displayed in the same figure), which decays only algebraically in $\gamma$ and only as $1/r$ with the code squeezing.

\section{Near-optimal performance under different noise channels}\label{sec:NOF}

The main goal of the bosonic codes defined and discussed in this paper is to find suitable codes that protect against squeezing errors. In practice, bosonic codes can only perform approximate error correction, since the QEC matrix does not purely collapse onto a scalar multiplying the code space projector as required by the Knill-Laflamme conditions \cite{KnillLaflamme_KLCond_1997}. In such approximate error correction settings, it is instructive to then quantify the theoretical performance limits of the codes. In this section, we study the near-optimal performance of the LGC and IHGC under various bosonic noise channels, and we compare them to other well-established bosonic codes such as the GKP and binomial codes. Note that even though the LGC has pathological logical operators, its codewords can still be used to define a two-dimensional (qubit) logical code space and the performance of using its finite-energy codewords to encode logical information can still be studied without needing to explicitly reference any ill-defined operator.

We begin by introducing the machinery needed to quantify the near-optimal performance of a code under a specified noise channel \cite{Zheng_NearOptPerf_2024}. For a given quantum channel $\mathcal{E}$, we define the channel fidelity \cite{Schumacher_EntFid_1995}
\begin{align}
    \mathcal{F}(\mathcal{E}):=\bra{\Phi}\mathcal{E}\otimes\mathbb{I}_{\text{ref}}(\dyad{\Phi})\ket{\Phi},
\end{align}
where $\ket{\Phi}$ is a purification of the maximally mixed state and $\mathbb{I}_{\text{ref}}$ is the identity operation on the reference system. Let $\mathcal{E}_{\text{enc}}$ be the encoding channel that encodes our information in the code space, and let $\mathcal{N}$ be some noise channel. Then, the optimal recovery channel for the specified noise channel, $\mathcal{R}_\text{opt}^{\mathcal{N}}$ is defined as the channel that achieves the optimal fidelity
\begin{align}
    \mathcal{F}_\text{opt}:=\max_{\mathcal{R}}\mathcal{F(\mathcal{R}\circ \mathcal{N}\circ\mathcal{E}_{\text{enc}}})=\mathcal{F}(\mathcal{R}_\text{opt}^{\mathcal{N}}\circ\mathcal{N}\circ\mathcal{E}_{\text{enc}}).
\end{align}
The optimal recovery channel can be found numerically (usually expensive large computations for bosonic codes) when the optimization problem is expressed as a semidefinite program \cite{Reimpell_IterativeSDP_2005,Fletcher_OptimumQECSDP_2007}. The near-optimal performance is achieved by the near-optimal recovery (transpose) channel, $\widetilde{\mathcal{R}}_{\text{opt}}^{\mathcal{N}}$ \cite{OhyaPetz_TransposeChannel_1993,Barnum_ReversingNearOptimal_2002}. Given the Kraus operator representation of the noise channel $\mathcal{N}\rightarrow \{ \hat{N}_j\}$ and the maximally mixed state of the code\footnote{In the cases where the codewords are orthogonal, this is also proportional to code space projector.} $\hat{\Sigma}=(\dyad{\bar{0}}+\dyad{\bar{1}})/2$, the near-optimal recovery channel admits a Kraus operator representation $\widetilde{\mathcal{R}}_{\text{opt}}^{\mathcal{N}}\rightarrow \{\hat{\widetilde{R}}_j\},$
\begin{align}
    \hat{\widetilde{R}}_j:=\hat{\Sigma}^{1/2} \hat{N}_j^\dagger\left(\mathcal{N}(\hat{\Sigma})\right)^{-1/2}.
\end{align}
The importance of this recovery channel is signified in the fact that it provides the following two-sided bound on the optimal infidelity:
\begin{align}
    \frac{1}{2}(1-\widetilde{\mathcal{F}}_\text{opt})\leq 1- \mathcal{F}_\text{opt}\leq 1- \widetilde{\mathcal{F}}_{\text{opt}},\label{eq:PetzBound}
\end{align}
where
\begin{align}
\widetilde{\mathcal{F}}_{\text{opt}}=\mathcal{F}(\widetilde{\mathcal{R}}_{\text{opt}}^{\mathcal{N}}\circ \mathcal{N}\circ \mathcal{E}_{\text{enc}}).
\end{align}
Furthermore, the near-optimal fidelity has a compact expression that relies solely on the QEC matrix, $M$, \cite{Zheng_NearOptPerf_2024}
\begin{align}
    \widetilde{\mathcal{F}}_{\text{opt}}=\frac{1}{d_L^2}\norm{\Tr_L \sqrt{M}}_F^2,\label{eq:ZhengF}
\end{align}
where $\Tr_L$ denotes the partial trace over the code space, $\norm{.}_F$ denotes the Frobenius norm and $d_L$ is the dimension of the code space. This expression applies to orthonormal codewords. The finite-energy codewords $\ket{\bar{0}^\gamma}$ and $\ket{\bar{1}^\gamma}$ are normalized but only approximately orthogonal. We therefore orthonormalize them symmetrically,
\begin{align}\label{eq:Lowdin}
    \ket{\tilde{\mu}^\gamma}=\sum_{\nu}\left(G^{-1/2}\right)_{\nu\mu}\ket{\bar{\nu}^\gamma},\qquad G_{\mu\nu}=\langle\bar{\mu}^\gamma|\bar{\nu}^\gamma\rangle,
\end{align}
which leaves the code space unchanged, and evaluate Eq.~\eqref{eq:ZhengF} with the QEC matrix of the orthonormalized codewords; $\hat{\Sigma}$ is then the maximally mixed state $P_{\rm code}/2$ on the code space. Equivalently, the inverse Gram matrix can be inserted directly into the QEC matrix $M$ of the original codewords, $\widetilde{\mathcal{F}}_{\text{opt}}=d_L^{-2}\norm{\Tr_L\sqrt{(G^{-1}\otimes I)M}}_F^2$ [Eq.~(S43) of Ref.~\cite{Zheng_NearOptPerf_2024}]. For the GKP and IHGC codes, the overlap is negligible over most of the range of $\gamma$ considered, and this step has no effect there; it matters for the LGC, whose codewords overlap substantially, and for all grid codes at the largest values of $\gamma$.

\begin{figure}[t]
\centering
\includegraphics[scale=.88,trim={0cm 0cm 0cm 0cm}]{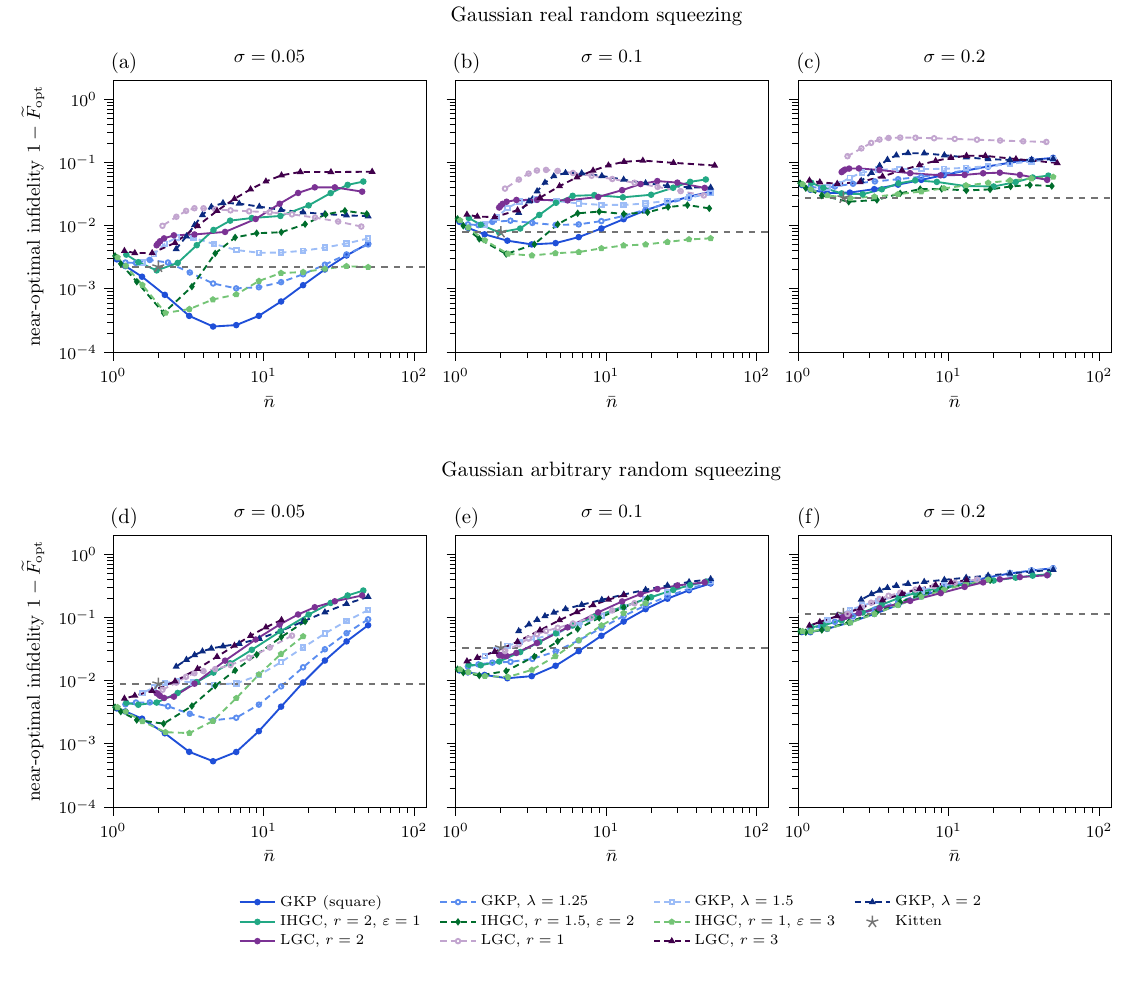}
\caption{\label{fig:NORIF_Sqz} {Near-optimal performance under Gaussian real and arbitrary random squeezing noise. }}
\end{figure}

\begin{figure}[t]
\centering
\includegraphics[scale=.88,trim={0cm 0cm 0cm 0cm}]{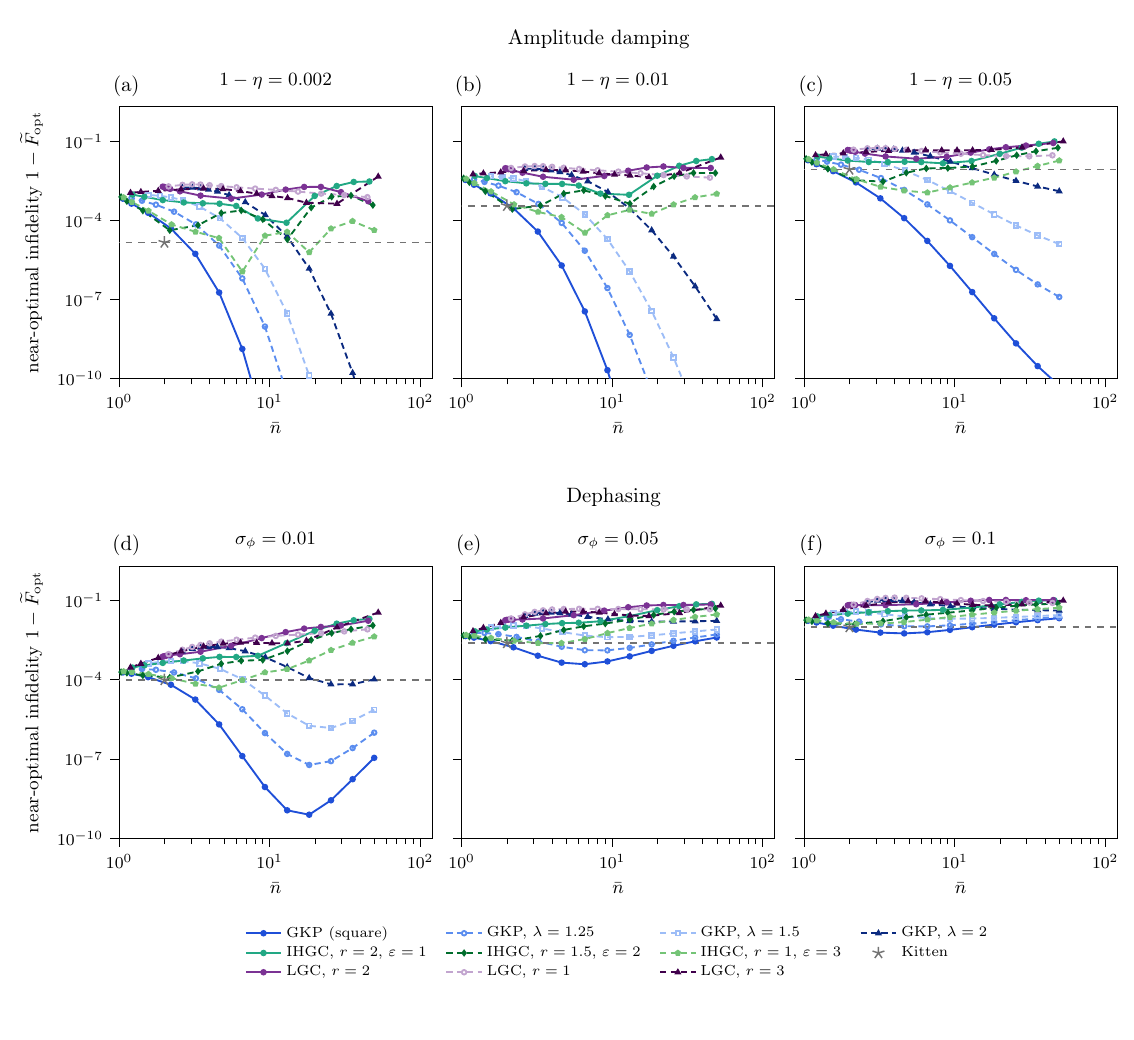}
\caption{\label{fig:NORIF_loss_deph} {Near-optimal performance under amplitude damping and dephasing noise.}}
\end{figure}

We now consider the near-optimal performance of the LGC, IHGC, GKP and binomial codes under various noise channels. We quantify the performance of the different codes at a fixed energy cost $\bar{n}$ that is defined as
\begin{align}
    \bar{n}=\Tr(\hat{\Sigma}\adag\aop).
\end{align}
For the Fock-damped grid codes, $\bar{n}\simeq1/(2\gamma)$, so that the range $\gamma\in[10^{-2},0.5]$ considered here corresponds to $\bar{n}\approx1$--$50$.
For the binomial code, we consider the specific $(0;4;2)$ binomial (kitten) code with codewords
\begin{align}
    \ket{\bar{0}}_{\texttt{kitten}}:=\frac{1}{\sqrt{2}}(\ket{0}+\ket{4})\qquad \text{and} \qquad \ket{\bar{1}}_{\texttt{kitten}}:=\ket{2},
\end{align}
which fixes $\bar{n}=2$; in Figs.~\ref{fig:NORIF_Sqz} and~\ref{fig:NORIF_loss_deph}, its infidelity is shown as a horizontal reference level, although the code exists only at $\bar{n}=2$. In the cases of the other codes, their energy cost is parameterized by the regularization parameter. We strictly rely on the physical Fock-damping regularization, $E(\gamma)=e^{-\gamma \adag\aop}$. For code-specific properties, we use the GKP square lattice, whereas we set $r=2$ for the LGC and IHGC. Furthermore, unless stated otherwise, we set $\varepsilon=1$ for the IHGC.

We now define the noise channels of interest starting with the Gaussian real random squeezing channel, which can be expressed as
\begin{align}
    \mathcal{S}_{\text{real},\sigma}(\hat{\rho}):=\int_{\mathbb{R}}d\eta\,\frac{e^{-\eta^2 /2\sigma^2}}{\sqrt{2\pi\sigma^2}}\hat{S}(\eta)\hat{\rho}\hat{S}^\dagger(\eta),
\end{align}
where the state is squeezed with real values randomly sampled from a Gaussian distribution. This channel defines a one-parameter semigroup generated by\begin{align}
    \dot{\hat{\rho}}=-\frac{D}{2}[\hat{v},[\hat{v},\hat{\rho}]]
\end{align}
with $\sigma^2=Dt$ ($t$ is time) and $\hat{v}$ being the generator of real squeezing. This also means that $\mathcal{S}_{\text{real},\sigma_1}\circ\mathcal{S}_{\text{real},\sigma_2}=\mathcal{S}_{\text{real},\sqrt{\sigma_1^2 +\sigma_2^2}}$. We also define the Gaussian arbitrary random squeezing channel as
\begin{align}
    \mathcal{S}_{\text{arb},\sigma}(\hat{\rho}):=\int_{\mathbb{C}}d^2\zeta\,\frac{e^{-|\zeta|^2 /\sigma^2}}{{\pi\sigma^2}}\hat{S}(\zeta)\hat{\rho}\hat{S}^\dagger(\zeta),
\end{align}
where $d^2\zeta=d\text{Re}(\zeta)d\text{Im}(\zeta).$ This normalization gives $\mathbb{E}|\zeta|^2=\sigma^2$, matching the mean squared squeezing $\mathbb{E}[\eta^2]=\sigma^2$ of the real channel; each of $\text{Re}(\zeta)$ and $\text{Im}(\zeta)$ then has variance $\sigma^2/2$. Due to the composition of arbitrary squeezing, $\hat{S}(\zeta_1)\hat{S}(\zeta_2)\propto\hat{S}(\zeta_3)\hat{R}(\theta)$, we do not obtain a one-parameter semigroup, and the composition of two different Gaussian arbitrary random squeezing channels does not reduce into a simple form. Additionally, we consider two commonly-studied noise channels: the amplitude damping (bosonic loss) and dephasing channels. The amplitude damping channel using its Kraus operator representation can be expressed as
\begin{align}
    \mathcal{N}_{\text{loss},\eta}(\hat{\rho})=\sum_{l=0}^\infty \hat{A}_l \hat{\rho}\hat{A}_l^\dagger,\qquad \text{where} \qquad \hat{A}_l=\sqrt{\frac{(1-\eta)^l}{l!}}\eta^{\adag\aop/2}\aop^l
\end{align}
with $\eta=e^{-\kappa t}$ being the transmissivity that corresponds to a single-photon loss rate $\kappa$. The dephasing channel can also be written using its Kraus operator representation as
\begin{align}
    \mathcal{N}_{\text{dephasing},\eta_{\phi}}(\hat{\rho})=\sum_{l=0}^\infty \hat{B}_l \hat{\rho}\hat{B}_l^\dagger, \qquad \text{where} \qquad {\hat{B}_l=\sqrt{\frac{\eta_\phi^l}{l!}}e^{-\eta_\phi (\adag\aop)^2/2}(\adag\aop)^l}
\end{align}
with $\eta_\phi=\kappa_\phi t$ that is parameterized by a dephasing rate $\kappa_\phi$. This channel maps $\rho_{mn}\mapsto e^{-\eta_\phi(m-n)^2/2}\rho_{mn}$, i.e., it is a random rotation $e^{-i\phi\adag\aop}$ with $\phi$ Gaussian distributed with variance $\sigma_\phi^2=\eta_\phi$. While the LGC and IHGC are designed to protect against squeezing errors, loss and dephasing are common noise sources even in systems where squeezing noise is also present.

All near-optimal infidelities in this section (and in App.~\ref{app:OtherSqz}) are computed in the Fock space truncated at $N=1000$ photons, using exact Kraus representations of the four noise channels on the truncated space. We performed a convergence study with the fixed cutoffs $N=1000$, $2000$ and $10^4$, which shows that the plotted infidelities are converged in $N$; in particular, the values obtained with the cutoff above lie on the converged curves. The numerical procedure and the convergence study are described in App.~\ref{app:Numerics} (Fig.~\ref{fig:Convergence}).

The near-optimal performance under Gaussian real random squeezing noise is presented in Fig.~\ref{fig:NORIF_Sqz}. For weaker noise strength, $\sigma=0.05$, the GKP code outperforms all other codes for all energy costs considered ($\bar{n}\approx1$--$50$) reaching the lowest infidelity, $\approx2.5\times10^{-4}$, around $\bar{n}\approx4.6$. The gap between all codes shrinks for noise strength $\sigma=0.1$, with the GKP and kitten codes having a similar infidelity for around the same energy cost. The IHGC performs as well as the GKP and kitten codes for about 10 times the number of photons. 
Remarkably, for stronger noise, $\sigma=0.2$, the IHGC outperforms all codes, with the LGC being the second best. 
The IHGC overtakes the GKP code for $\bar{n}\gtrsim10$ and reaches $5.9\times10^{-3}$ at $\bar{n}\approx46$, about five times below the best GKP ($3.1\times10^{-2}$) and kitten ($2.8\times10^{-2}$) values. Since this gap exceeds the factor of two in Eq.~\eqref{eq:PetzBound}, the ordering of the IHGC with respect to these two codes also holds for the optimal recovery. The intuition here is that for small and intermediate real squeezing noise strengths, we can approximately decompose the squeezing operator as a linear combination of small displacements and, alternatively, as a linear combination of photon loss, photon gain and dephasing events, which make these errors suitable for correction with GKP and kitten codes, respectively. However, for larger values squeezing noise strengths, the decomposition of the errors into superpositions of displacements and, alternatively, into powers of creation and annihilation operators yields errors outside the correctable regions of the GKP and kitten codes, respectively, which explains the improved performance of the LGC and IHGC. Concretely, a rescaling $q\mapsto e^{-\eta}q$ displaces a GKP peak at $q$ by $\approx\eta q$, which exceeds the correctable $\sqrt{\pi}/2$ for the outer peaks $|q|\gtrsim\sqrt{\pi}/(2|\eta|)$, whereas it shifts every peak of the LGC by the same amount $\eta$ in $\hat{u}$, and every peak of the IHGC by at most $|\eta|$ in $\hat{u}_\varepsilon$ [Eq.~\eqref{eq:feta}]. For the ideal LGC, the real squeezing channel thus produces a logical error whenever $\eta$ falls outside $(-r/4,r/4)$ modulo $r$; to leading order, this probability is $\text{erfc}[r/(4\sqrt{2}\sigma)]$, i.e., $1.2\times10^{-2}$, $5.7\times10^{-7}$ and $1.5\times10^{-23}$ for $\sigma=0.2$, $0.1$ and $0.05$ at $r=2$. 
At $\sigma=0.2$, the finite-energy LGC is close to this ideal value, while the IHGC, for which the squeezing-induced shifts are smaller than $|\eta|$ in the region $|q|\lesssim\varepsilon$, goes below it. At weaker noise, the infidelities of the finite-energy LGC and IHGC are instead set by the finite-energy envelope and the residual codeword overlap. Although we restricted the code squeezing parameter to $r=2$ and $\varepsilon=1$, we explore the near-optimal performance as a function of $r$ and $\varepsilon$ in App.~\ref{app:OtherSqz}.

In the case of Gaussian arbitrary random squeezing, also seen in Fig.~\ref{fig:NORIF_Sqz}, we find the GKP code to be the best at all energy costs considered and all noise strengths. Most of this ensemble squeezes along directions other than $q$, which correspond to shifts of neither $\hat{u}$ ($\hat{u}_\varepsilon$) nor $\hat{v}$ ($\hat{v}_\varepsilon$). Interestingly, the overall performance of all codes is about an order of magnitude worse than in the case of Gaussian real random squeezing, and at some energy costs, the gap is more than that. For stronger arbitrary squeezing noise strength, $\sigma=0.2$, at energy costs of $\bar{n}\gtrsim10$, the infidelity of all but the kitten code coincide. These results suggest that correcting arbitrary direction squeezing errors is a significant challenge, whereas correcting squeezing errors in a fixed (a priori known) direction is a manageable problem, with our constructed codes performing best when the noise is strong.

For the amplitude damping channel, shown in Fig.~\ref{fig:NORIF_loss_deph}, in general, the GKP code achieves the lowest infidelities with the kitten code outperforming it at $\bar{n}=2$. Surprisingly, at low loss, $1-\eta=0.002$, the IHGC can reach $\sim10^{-4}$ infidelity at a cost of $\bar{n}\approx 13$, while for $1-\eta\leq10^{-2}$ the infidelity of the GKP code drops below the lower edge of the figure ($10^{-10}$) and, at the largest $\bar{n}$, reaches the double-precision floor of our numerics ($\sim10^{-14}$). This suggests that weaker amplitude damping strengths can be reasonably approximated using IHGC Pauli errors. In the case of dephasing, we find similar trends to the amplitude damping channel in terms of the GKP code reaching the lowest infidelities. However, for intermediate and strong dephasing strengths, the GKP code does not maintain the same low infidelities it does as under amplitude damping. These findings, for the GKP and kitten codes, match previous results reported in the literature \cite{Albert_PerformanceBosonicCodes_2018,Guo_PerformanceRatesGKP_2025}. The performance of the IHGC under dephasing is comparable to its performance under amplitude damping owing to a similar explanation that dephasing at weaker strengths can be reasonably approximated as an IHGC Pauli error. The LGC performance under both the amplitude damping and dephasing channels is the worst among all the codes. Taken together, these results indicate that an advantage of the IHGC in practice requires multiplicative noise along a known quadrature to dominate over loss and dephasing; a study of simultaneous multiple noise sources, e.g. amplitude damping and Gaussian real random squeezing, requires master equation simulations as the channels do not necessarily commute and is left for future work.

\section{Conclusions and Outlook}\label{sec:Conc}

We constructed a squeezing-invariant bosonic qudit code from the eigenstates of the squeezing operator, namely, the logarithmic grid code (LGC). The code turned out to correspond to the GKP code in the transformed quadratures $\hat{u}=\log|\q|$ and $\hat{v}=(\q\p+\p\q)/2$. However, the LGC  possesses a pathology with some of its logical operators that maps some finite-energy states to infinite-energy states, which is not cured by any choice of finite-energy regularization. Nevertheless, from its construction, we distilled a crucial prescription: finding an alternative set of conjugate quadrature variables and constructing the GKP code with them. Using this prescription, we constructed a well-behaved, pathology-free deformed version of the LGC that asymptotically recovers the squeezing-invariance, namely, the inverse hyperbolic grid code (IHGC).

Next, we studied the near-optimal performance of the LGC and IHGC under various noise channels, and we benchmarked them against the square GKP and (0;4;2) binomial (kitten) codes. 
We found the LGC and IHGC to outperform the other codes for fixed direction strong squeezing noise. Surprisingly, we also found the IHGC to tolerate and correct weak amplitude damping noise.

While we benchmarked the near-optimal performance of the constructed codes, we did not outline an explicit implementation with gates and measurements. Of course, with universal control over the oscillator Hilbert space using a set of Gaussian and non-Gaussian Hamiltonians \cite{Lloyd_QCCV_1999, Arzani_EffectiveDesc_2025} or an interaction with an auxiliary two-level system \cite{Eickbusch_FastUnivControl_2022}, we can implement the desired gates and measurements to a desired precision. Given the nonlinear transformations involved in constructing the IHGC, we expect the required circuit depths (using both oscillator-only control and interactions with an auxiliary two-level system) to be quite large---larger than GKP gate and state preparation circuit depths, for example. It is worth noting that for measurements, $\q$ homodyne measurements can be leveraged by nonlinearly binning the values according to the transformation of the specific code, e.g. $\hat{u}_\varepsilon=\text{arcsinh}(\q/\varepsilon)$. We leave the implementation of the gates and measurements along with their optimization for a specific platform such as photonics, superconducting circuits or ion traps for future work.

Another interesting future direction is to consider alternative deformations of the LGC either using a different single-mode transformation, e.g. some other function to approximate the generator of real squeezing, or using multiple oscillators, where a second oscillator quadrature variables can be used to remove the pathology. This also paves the way for exploring the construction of other bosonic codes by simply constructing a transformed set of conjugate quadrature variables and considering other well-established bosonic codes such as cat and binomial codes rather than just GKP codes.

An inadvertent sensing result stemming from the GKP code is that the linearly spaced grid states can optimally perform two-parameter estimation of an arbitrary displacement within an energy bound defined by the lattice spacing \cite{Duivenvoorden_GridSensor_2017,Labarca_GKPSensingSBS_2026}. Our near-optimal performance results show that for a fixed (a priori known) squeezing direction, the IHGC and LGC can recover logical information better than other codes. While this is a QEC problem, it can be reformulated as a sensing problem seeking to estimate the squeezing error value. An interesting future research direction here is to perform a quantitative study of single- and two-parameter estimations of squeezing (magnitude and direction) using many copies of the IHGC codewords.

Overall, our results reveal the unique nature of squeezing-invariance in the Hilbert space and the trouble with regularizing it. They also show the potential promising application of squeezing-invariant codes to protect against multiplicative Gaussian noise. We believe these results will be of use to the wider bosonic quantum information community.

After the completion of our manuscript, we became aware of Ref.~\cite{Roberts_BosonicCodesCompPhSp_2026}, which studies the construction of bosonic codes from compact phase spaces. This includes codes whose stabilizer group is $SU(1,1)$ and the complications arising from such stabilizer groups, which we discussed in Sec.~\ref{sec:NoGoEmbedding} and App.~\ref{app:SU_proof}.

\begin{acknowledgments}
We thank Rafael N. Alexander, Sisi Zhou, Jonathan Pelletier and Sahel Ashhab for useful discussions. AI usage: we acknowledge the use of Anthropic Claude Opus in verifying calculations and making figures; we take full responsibility for the validity of the ideas and results developed and presented here.
\end{acknowledgments}

\section*{Data availability}
The data that support the findings of this article are not publicly available. The data are
available from the authors upon reasonable request.

\bibliography{paper}
\appendix

\onecolumngrid

\section{Knill--Laflamme conditions}\label{sec:KL}

We recall the ideal Knill--Laflamme (KL) conditions for the square GKP
code, which provide the reference calculation for the LGC and IHGC in
the $(\hat u,\hat v)$ and $(\hat u_\varepsilon,\hat v_\varepsilon)$
representations.
The ideal codewords are
\begin{align}
    \ket{\bar j}
    =\sum_{n\in\mathbb Z}\ket{(2n+j)\sqrt{\pi}}_q,
    \qquad j=0,1.
\end{align}
For displacement errors, the QEC matrix is
\begin{align}
    M_{jk}^{ab}
    =\bra{\bar j}\hat D^\dagger(\alpha_a)
      \hat D(\alpha_b)\ket{\bar k}=\sum_{l,m\in\mathbb Z}
      {}_q\!\bra{(2l+j)\sqrt{\pi}}\,
      \hat D^\dagger(\alpha_a)\hat D(\alpha_b)
      \ket{(2m+k)\sqrt{\pi}}_q ,
    \label{eq:KL-QEC-definition}
\end{align}
where $\hat D(\alpha)=e^{\alpha\hat a^\dagger-\alpha^*\hat a}$. For a generic $\alpha$, the displacement acts as
\begin{align}
    \hat D(\alpha)\ket q_q
    &=
    e^{i\operatorname{Re}(\alpha)\operatorname{Im}(\alpha)}
    e^{-i\sqrt{2}\operatorname{Re}(\alpha)\hat p}
    e^{i\sqrt{2}\operatorname{Im}(\alpha)\hat q}\ket q_q
    \nonumber\\
    &=
    e^{i\operatorname{Re}(\alpha)\operatorname{Im}(\alpha)
       +i\sqrt{2}\operatorname{Im}(\alpha)q}
    |q+\sqrt{2}\operatorname{Re}(\alpha)\rangle_q .
\end{align}
We define $x_a=\operatorname{Re}(\alpha_a)$,
$y_a=\operatorname{Im}(\alpha_a)$, and
\begin{align}
    x=x_b-x_a,\qquad y=y_b-y_a,\qquad
    \phi_{ab}=x_a y_b-y_a x_b
    =\operatorname{Im}(\alpha_a^*\alpha_b).
\end{align}
Using \({}_q\!\langle q|q'\rangle_q=\delta(q-q')\), the QEC matrix becomes
\begin{align}
    M_{jk}^{ab}
    =
    \sum_{l,m\in\mathbb Z}
    e^{i(-x_a y_a+x_b y_b)
       -i\sqrt{2\pi}\,y_a(2l+j)
       +i\sqrt{2\pi}\,y_b(2m+k)}
    \delta\!\left(\sqrt{\pi}[2(l-m)+j-k]-\sqrt{2}x\right).
    \label{eq:KL-raw-sum}
\end{align}
The delta function imposes
$(2l+j)\sqrt{\pi}=(2m+k)\sqrt{\pi}+\sqrt{2}x$.
Using $-x_a y_a+x_b y_b-2y_a x=\phi_{ab}+xy$ and setting
$r=l-m$, Eq.~\eqref{eq:KL-raw-sum} therefore reduces to
\begin{align}
    M_{jk}^{ab}
    =
    e^{i\phi_{ab}+ixy+i\sqrt{2\pi}\,ky}
    \sum_{r\in\mathbb Z}
    \delta\!\left(\sqrt{\pi}(2r+j-k)-\sqrt{2}x\right)
    \sum_{m\in\mathbb Z}e^{2i\sqrt{2\pi}\,my}.
    \label{eq:KL-separated-sums}
\end{align}
With $t=\sqrt{\pi/2}$, we employ Poisson summation followed by Dirac delta rescaling to obtain
\begin{align}
    &\sum_{m\in\mathbb Z}e^{2i\sqrt{2\pi}\,my}
    =\sum_{s\in\mathbb Z}\delta(y/t-s)
      =t\sum_{s\in\mathbb Z}\delta(y-st),\\
    &\delta\!\left(\sqrt{\pi}(2r+j-k)-\sqrt{2}x\right)
    =\frac{1}{\sqrt{2}}\,
      \delta\!\left(x-t(2r+j-k)\right).
\end{align}
On the remaining support, $x=t(2r+j-k)$ and $y=st$, so
$xy+\sqrt{2\pi}\,ky=\pi s(2r+j+k)/2$. Hence
\begin{align}
    M_{jk}^{ab}
    =
    \frac{\sqrt{\pi}}{2}e^{i\phi_{ab}}
    \sum_{r,s\in\mathbb Z}
    e^{i\pi s(2r+j+k)/2}
    \delta\!\left(x-t(2r+j-k)\right)\delta(y-st).
    \label{eq:KL-general-kernel}
\end{align}

The KL conditions require
\begin{align}
    M_{jk}^{ab}=c_{ab}\delta_{jk},
    \qquad\text{i.e.}\qquad
    M_{01}^{ab}=M_{10}^{ab}=0,\quad M_{00}^{ab}=M_{11}^{ab},
    \label{eq:KL-requirement}
\end{align}
for every pair of allowed errors.
For $j\ne k$, $2r+j-k$ is odd, so the off-diagonal kernels have
nonzero coefficients at $x=(2r+1)t$, $y=st$.
These pairwise differences must be excluded.
For the diagonal entries, Eq.~\eqref{eq:KL-general-kernel} gives
\begin{align}
    M_{00}^{ab}-M_{11}^{ab}
    &=
    \frac{\sqrt{\pi}}{2}e^{i\phi_{ab}}
    \sum_{r,s\in\mathbb Z}
    (-1)^{rs}\bigl[1-(-1)^s\bigr]
    \delta(x-2rt)\delta(y-st).
    \label{eq:KL-diagonal-difference}
\end{align}
The bracket vanishes for even $s$ and equals $2$ for odd $s$.
Thus diagonal equality additionally excludes
$x=2rt$, $y=(2s+1)t$.
Consequently, ideal KL holds precisely when no allowed pair differs by
$t(m+in)$ with $m,n\in\mathbb Z$ and at least one of $m,n$ odd.
Differences outside $t\mathbb Z^2$ give zero overlaps, whereas
even--even lattice differences give equal diagonal overlaps and no
logical mixing.

To derive the largest centered rectangular error region, introduce
unknown half-widths $A,B>0$:
\begin{align}
    |\operatorname{Re}\alpha|<A,\qquad
    |\operatorname{Im}\alpha|<B.
\end{align}
Its pairwise differences fill $|x|<2A$, $|y|<2B$.
If $A>t/2$, the allowed pair $\alpha_a=-t/2$, $\alpha_b=t/2$
has the forbidden difference $(x,y)=(t,0)$.
Similarly, $B>t/2$ admits $\alpha_a=-it/2$, $\alpha_b=it/2$,
whose difference $(0,t)$ is forbidden.
Therefore $A,B\le t/2$ is necessary. It is also sufficient:
then $|x|,|y|<t$, and the difference region contains no point of
$t\mathbb Z^2$ except the allowed origin. The maximal half-widths
are therefore $A=B=t/2$, yielding
\begin{align}
    {
    |\operatorname{Re}\alpha|<\sqrt{\frac{\pi}{8}},
    \qquad
    |\operatorname{Im}\alpha|<\sqrt{\frac{\pi}{8}}.
    }
    \label{eq:KL-correctable-region}
\end{align}
For the derived region, only $r=s=0$ with $j=k$ contributes to
Eq.~\eqref{eq:KL-general-kernel}. On its support $x=y=0$,
$\alpha_b=\alpha_a$ and $\phi_{ab}=0$. Therefore,
\begin{align}
    {
    M_{jk}^{ab}
    =\underbrace{\frac{\sqrt{\pi}}{2}\delta(x)\delta(y)}_{c_{ab}}
      \delta_{jk},
    }
    \label{eq:KL-final}
\end{align}
which is the ideal KL condition.
Equivalently, since $\delta q=\sqrt{2}\operatorname{Re}\alpha$ and
$\delta p=\sqrt{2}\operatorname{Im}\alpha$, the
bounds on shifts in $\q$ and $\p$ are
\begin{align}
    |\delta q|<\frac{\sqrt{\pi}}{2},\qquad
    |\delta p|<\frac{\sqrt{\pi}}{2}.
\end{align}
The correctable rectangle $|\delta q|,|\delta p|<\sqrt{\pi}/2$ has area $\pi$; for a rectangular GKP code, obtained with the rescaling $\q\mapsto \lambda\q$ and $\p\mapsto\p/\lambda$, the area is unchanged.

With this derivation, we may now use the correspondence between the GKP code and constructed codes in their respective transformed conjugate coordinates to obtain the QEC matrix and the KL conditions in said coordinates. Then, mapping back to $(\q,\p)$ yields the physical KL conditions. Considering the LGC under errors of the form $E(\tau,\eta)=|\q|^{i\tau}\hat{S}(\eta)=e^{i\tau \hat{u}}e^{i\eta\hat{v}}$, which are displacements in $(\hat{u},\hat{v})$, from the GKP correctable region of a rectangular code, we inherit that $\{E(\tau,\eta)\}$ is a correctable error set for $|\tau|<\pi/r$ and $|\eta|<r/4$, where the area of the correctable region is $\pi$. The same holds true for the IHGC with errors of the form $E'(\tau,\eta)=e^{i\tau \hat{u}_{\varepsilon}}e^{i\eta\hat{v}_{\varepsilon}}$.

The errors $E'$ are, however, not the physical squeezing errors of the IHGC. As discussed in Sec.~\ref{sec:IHGC}, $\hat{S}(\eta)$ maps the $\hat{u}_\varepsilon$ eigenstate at $u$ to the one at $f_\eta(u)$ [Eq.~\eqref{eq:feta}], with $|f_\eta(u)-u|\leq|\eta|$. For $|\eta_a|,|\eta_b|<r/4$, the operator $\hat{S}^\dagger(\eta_a)\hat{S}(\eta_b)=\hat{S}(\eta_b-\eta_a)$ therefore moves every peak of $\ket{\bar{1}}$ by strictly less than $r/2$, the distance to the nearest peak of $\ket{\bar{0}}$ (and vice versa), so that the off-diagonal conditions $\bra{\bar{0}}\hat{S}^\dagger(\eta_a)\hat{S}(\eta_b)\ket{\bar{1}}=0$ hold exactly. The diagonal conditions hold only asymptotically: the induced shift is uniform, $\mp(\eta_b-\eta_a)$, only for $|q|\gg\varepsilon$, and the peak of $\ket{\bar{0}}$ at $q=0$, the only fixed point of $f_\eta$, has no counterpart in $\ket{\bar{1}}$. Physical squeezing errors with $|\eta|<r/4$ are therefore detectable, and approximately correctable with violations of the Knill--Laflamme conditions confined to the region $|q|\lesssim\varepsilon$.

\section{Finite-energy code regularization}\label{app:Regularization}

In this appendix, we derive the details of the code regularization using the Fock-damping operator, $E(\gamma)=e^{-\gamma \adag\aop},$ for both the LGC and IHGC.

The Mehler kernel for the Fock-damping operator is defined as \cite{Mehler_OriginalPaper_1866,Royer_StabFEGKP_2020}
\begin{align}
    K_\gamma (q,q')=\bra{q}_qe^{-\gamma \adag\aop}\ket{q'}_q=\frac{1}{\sqrt{\pi(1-e^{-2\gamma})}}\exp\left[ -\frac{\coth\gamma}{2}(q-q'\text{sech}\gamma)^2-\frac{\tanh\gamma}{2}q'^2\right].
\end{align}
Given the position wavefunction of any code's codeword that we seek to regularize, ${}_{q}\langle q|{\bar{j}}\rangle=\psi_{\bar{j}}(q)$, we obtain the finite-energy wavefunction as
\begin{align}
    \psi_{\bar{j}}^\gamma(q)&=\int \, dq' K_\gamma(q,q') \psi_{\bar{j}}(q').
\end{align}
In the cases of the LGC and IHGC, this evaluates to
\begin{align}
    \psi_{\bar{j}}^\gamma(q)=\begin{cases}
        \frac{1}{ \sqrt{\pi(1-e^{-2\gamma})}}\sum_{k\in\mathbb{Z}}\mathcal{V}_{k}^{(j)}\left(\mathcal{G}(q;\mu_k^{(j)},\tanh\gamma)+\mathcal{G}(q;-\mu_k^{(j)},\tanh\gamma)\right), & \text{LGC},\\ \frac{1}{\sqrt{\pi(1-e^{-2\gamma})}}\sum_{k\in\mathbb{Z}}\mathcal{V}_{k}^{(j)}\mathcal{G}(q;\mu_k^{(j)},\tanh \gamma),& \text{IHGC},
    \end{cases}
\end{align}
where
\begin{align}
    \mu^{(j)}_k=\begin{cases}
        e^{(k+j/2)r}\text{sech}\gamma,& \text{LGC},\\ q_{k,j}\text{sech}\gamma, & \text{IHGC},  
    \end{cases}, \qquad \qquad \mathcal{V}_{k}^{(j)}=\begin{cases}
        e^{(k+j/2)r/2}\exp(-\tfrac{1}{2}\tanh\gamma\,e^{(2k+j)r}),& \text{LGC},\\ (q_{k,j}^2 +\varepsilon^2)^{1/4}\exp(-\tanh\gamma \, q_{k,j}^2/2),& \text{IHGC},
    \end{cases}
\end{align}
$q_{k,j}=\varepsilon\sinh((k+j/2)r)$ and $\mathcal{G}(x;\mu,\sigma^2)=\exp(-(x-\mu)^2/(2\sigma^2)).$ As for the normalization of the finite-energy codewords, we have
\begin{align}
    |\bar{j}^\gamma\rangle=E(\gamma)\ket{\bar{j}}/\mathcal{N}_{\bar{j}}^\gamma,
\end{align}
where
\begin{align}
    \left(\mathcal{N}_{\bar{j}}^\gamma\right)^2=\bra{\bar{j}}e^{-2\gamma\adag\aop}\ket{\bar{j}}= \begin{cases}
        \frac{2}{\sqrt{\pi(1-e^{-4\gamma})}}\sum_{n,m\in\mathbb{Z}}\mathcal{V}_{n}^{(j)}\mathcal{V}_{m}^{(j)}\left(\exp\left(-\frac{(\mu_{n}^{(j)}-\mu_m^{(j)})^2}{4\tanh\gamma}\right)+\exp\left(-\frac{(\mu_{n}^{(j)}+\mu_m^{(j)})^2}{4\tanh\gamma}\right)\right),&\text{LGC},\\ \frac{1}{\sqrt{\pi(1-e^{-4\gamma})}}\sum_{n,m\in\mathbb{Z}}\mathcal{V}_{n}^{(j)}\mathcal{V}_{m}^{(j)}\left(\exp\left(-\frac{(\mu_{n}^{(j)}-\mu_m^{(j)})^2}{4\tanh\gamma}\right)\right),&\text{IHGC},
    \end{cases}
\end{align}
where $\mu_{a}^{(j)}$ and $\mathcal{V}_a^{(j)}$ correspond to the peak positions and envelope terms for the respective code defined earlier. These expressions can be further compactified by using Jacobi theta functions \cite{Royer_StabFEGKP_2020}.

\section{No two squeezing operators anti-commute}\label{app:SU_proof}
In this appendix, we prove that no two squeezing operators anticommute, which forbids the embedding of a Pauli algebra needed to encode a qubit using squeezing operators alone.

Each squeezing operator acts on the quadratures as a matrix,
\begin{align}\label{eq:SympMatrix}
    \hat{S}^\dagger(\zeta)\begin{pmatrix}\q\\ \p\end{pmatrix}\hat{S}(\zeta)=A_\zeta\begin{pmatrix}\q\\ \p\end{pmatrix},\qquad A_\zeta=O_\phi\begin{pmatrix}e^{-|\zeta|}&0\\0&e^{|\zeta|}\end{pmatrix}O_\phi^T,
\end{align}
where $\zeta=|\zeta|e^{i\phi}$ and $O_\phi$ is the rotation matrix corresponding to $\hat{R}(\phi/2)$. The columns of $O_\phi$ are the squeezing axes. An overall sign of an operator cancels in $\hat{S}^\dagger(\cdots)\hat{S}$, so anticommuting squeezing operators would correspond to \emph{commuting} matrices; this is the case that the proof below excludes.
\\

\noindent\textbf{Proposition 2.} Two squeezing operators $\hat{S}(\zeta_1)$ and $\hat{S}(\zeta_2)$, with arbitrary complex $\zeta_1,\zeta_2\in\mathbb{C}$, cannot anticommute.
\\

\noindent\textit{Proof.} Suppose $\hat{S}(\zeta_1)\hat{S}(\zeta_2)=-\hat{S}(\zeta_2)\hat{S}(\zeta_1)$, with $\zeta_k=|\zeta_k|e^{i\phi_k}\in\mathbb{C}\setminus\{0\}$ for $k=1,2$ (if one of them vanishes, that operator is the identity, which commutes with everything). Conjugating $\q$ and $\p$ by both sides of the assumed relation gives $A_{\zeta_1}A_{\zeta_2}=A_{\zeta_2}A_{\zeta_1}$, since the minus sign cancels. $A_{\zeta_1}$ has the two distinct eigenvalues $e^{\mp|\zeta_1|}$, each with a single eigenvector. If $A_{\zeta_1}x=\lambda x$, then $A_{\zeta_1}(A_{\zeta_2}x)=A_{\zeta_2}A_{\zeta_1}x=\lambda(A_{\zeta_2}x)$, so $A_{\zeta_2}x$ is again an eigenvector of $A_{\zeta_1}$ with eigenvalue $\lambda$, i.e., it is parallel to $x$. Hence the eigenvectors of $A_{\zeta_1}$ are also eigenvectors of $A_{\zeta_2}$: the two operators squeeze along the same pair of axes. This fixes $\phi_2=\phi_1$ modulo $\pi$, so that $\zeta_2=t\,\zeta_1$ for some real $t$. With $\hat{G}=(e^{i\phi_1}\aop^2-e^{-i\phi_1}\adag{}^2)/2$, we have $\hat{S}(\zeta_1)=e^{|\zeta_1|\hat{G}}$ and $\hat{S}(\zeta_2)=e^{t|\zeta_1|\hat{G}}$. Exponentials of the same operator commute, so $\hat{S}(\zeta_1)\hat{S}(\zeta_2)=\hat{S}(\zeta_2)\hat{S}(\zeta_1)$. Combined with the original assumption, this gives $2\hat{S}(\zeta_1)\hat{S}(\zeta_2)=0$, which is impossible for unitary operators. \qedsymbol
\begin{figure}[ht]
\centering
\includegraphics[scale=.95,trim={0cm 0cm 0cm 0cm}]{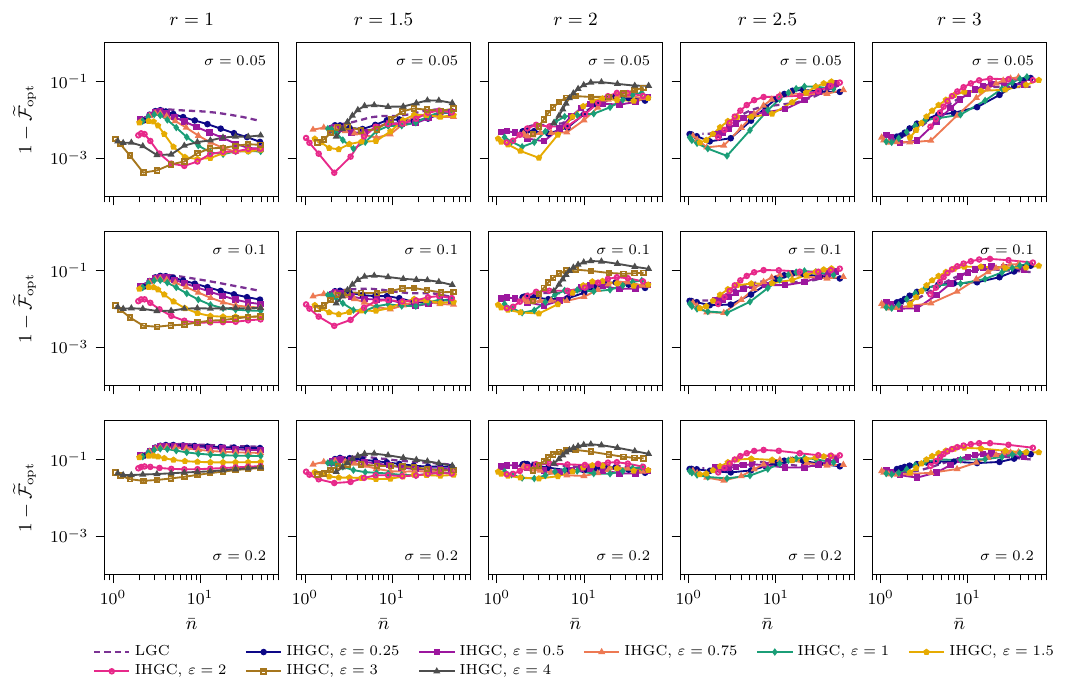}
\caption{\label{fig:RealSqz_r_eps_dep} {Dependence of the near-optimal performance of the LGC and IHGC under Gaussian real random squeezing on the code squeezing $r$ and renormalization parameter $\varepsilon$.}}
\end{figure}

\section{Near-optimal performance for different $r$ and $\varepsilon$}\label{app:OtherSqz}

\begin{figure}[t]
\centering
\includegraphics[scale=.95,trim={0cm 0cm 0cm 0cm}]{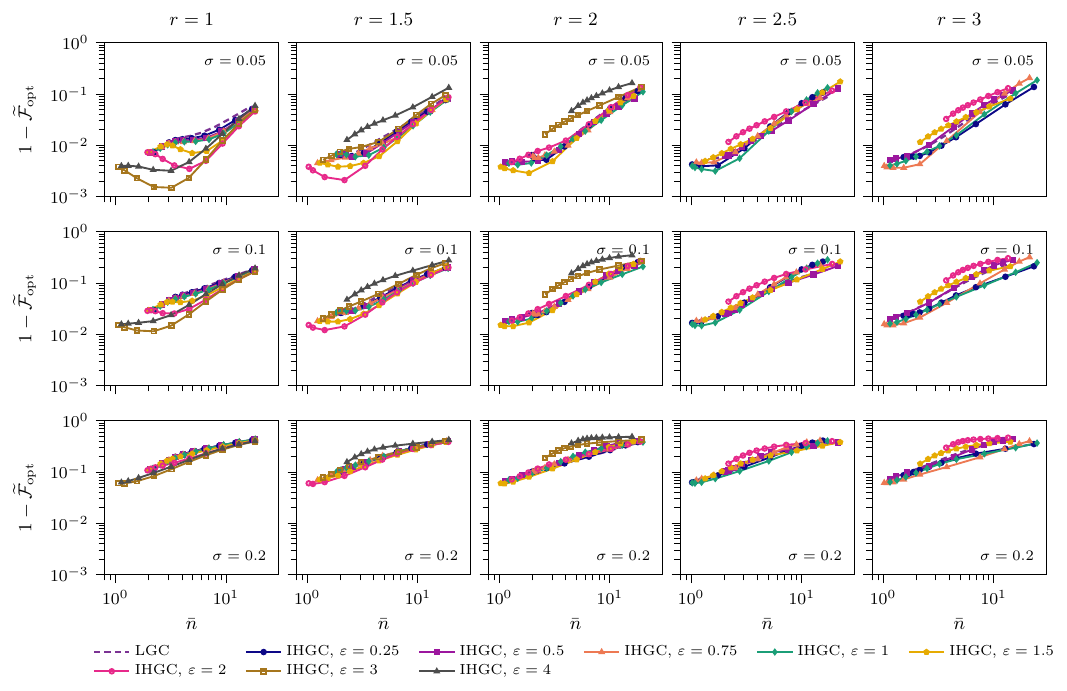}
\caption{\label{fig:ArbSqz_r_eps_dep} {Dependence of the near-optimal performance of the LGC and IHGC under Gaussian arbitrary random squeezing on the code squeezing $r$ and renormalization parameter $\varepsilon$.}}
\end{figure}

In this appendix, we explore the dependence of the near-optimal performance under Gaussian real and arbitrary random squeezing noises on the code squeezing $r$ and renormalization parameter $\varepsilon$. The near-optimal infidelities in Figs.~\ref{fig:RealSqz_r_eps_dep} and~\ref{fig:ArbSqz_r_eps_dep} are computed exactly as in Sec.~\ref{sec:NOF}: Fock-damped codewords, symmetrically orthonormalized according to Eq.~\eqref{eq:Lowdin}, the near-optimal fidelity of Eq.~\eqref{eq:ZhengF}, the exact real random squeezing channel, the same 13 values of $\gamma\in[10^{-2},0.5]$ and the same Fock cutoff $N=1000$. For arbitrary random squeezing, we restrict to $\gamma\geq2.7\times10^{-2}$ ($\bar{n}\lesssim20$). The convergence study of App.~\ref{app:Numerics} (Fig.~\ref{fig:Convergence}) includes LGC and IHGC configurations with $1\leq r\leq3$ and $1\leq\varepsilon\leq4$ under both squeezing channels.

The main idea behind the deformation of the LGC into the IHGC is the fact that as $\varepsilon\rightarrow0$, the approximate squeezing-invariance of the IHGC improves. Thus, in principle, we would expect that the performance of IHGC in recovering from squeezing (using the near-optimal/Petz recovery channel) to improve for smaller $\varepsilon$. However, this is not the case. First, we note that the LGC, which is the limit of $\varepsilon\rightarrow0$ (in the sense discussed in Sec.~\ref{sec:IHGC}), performs worse than the IHGC for all $\varepsilon$ considered, under all noise channels; this comparison is within the LGC/IHGC family, and under strong real squeezing the LGC still outperforms the GKP and kitten codes (Sec.~\ref{sec:NOF}). This is in part due to the large codeword overlap in the LGC as shown in Fig.~\ref{fig:FE_Codeword_Overlap}. Thus, while using smaller $\varepsilon$, in principle, makes the squeezing invariance less approximate, it also makes the codeword overlap larger. The greatly diminishing codeword overlap with larger $\varepsilon$ turns out to be much more important than being closer to exact squeezing invariance. The advantage of the IHGC at $\varepsilon\approx1$ therefore does not stem from exact squeezing invariance alone, but from combining the multiplicative (logarithmic) peak spacing at $|q|\gg\varepsilon$, which turns squeezing into nearly uniform shifts of $\hat{u}_\varepsilon$, with well-separated, nearly orthogonal codewords near the origin. In other words, a code with well-resolved squeezed peaks and vanishing codeword overlap placed on a nonlinearly-spaced lattice can perform well in correcting squeezing errors with a near-optimal decoder and correction operation.

We find that the IHGC with $\varepsilon=1$ performs mostly best for all channels considered as quantified by the minimum reachable infidelity for the lowest energy cost. The full spectrum of results are exhibited in Fig.~\ref{fig:RealSqz_r_eps_dep} and~\ref{fig:ArbSqz_r_eps_dep} for Gaussian real and arbitrary random squeezing, respectively. In the case of Gaussian real random squeezing with $\sigma=0.05$ for $r=1.5$ and $r=2$, the code with $\varepsilon=0.75$ slightly outperforms that of $\varepsilon=1$. We find similar trends for the amplitude damping and dephasing channels with $\varepsilon=0.75$ and $1$ performing best, but we do not show the figures here for brevity.

\section{Numerical methods}\label{app:Numerics}
In this appendix, we describe how the near-optimal infidelities of Sec.~\ref{sec:NOF} and App.~\ref{app:OtherSqz} are computed.

\textit{Fock truncation.} All states and operators are represented in $\text{span}\{\ket{0},\dots,\ket{N-1}\}$ with $N=1000$. This cutoff is used for all figures in Sec.~\ref{sec:NOF} and App.~\ref{app:OtherSqz}; its adequacy is checked below. For every codeword, we record the weight $\sum_{n\geq0.8N}|\langle n|\bar{j}^\gamma\rangle|^2$ as a truncation diagnostic.

\textit{Codewords.} All three grid codes are combs $\ket{\bar{j}}=\sum_k c_{k,j}\ket{q_{k,j}}_q$, with $q_{k,j}=(2k+j)\sqrt{\pi}$ and $c_{k,j}=1$ for the GKP code, and with the peak positions and weights of Secs.~\ref{sec:LGC} and~\ref{sec:IHGC} for the LGC and IHGC. The Fock amplitudes of the regularized codewords are
\begin{align}
    \langle n|\bar{j}^\gamma\rangle\propto e^{-\gamma n}\sum_k c_{k,j}\,\varphi_n(q_{k,j}),\qquad \varphi_n(q)=\frac{H_n(q)e^{-q^2/2}}{\pi^{1/4}\sqrt{2^n n!}},
\end{align}
followed by normalization. The Hermite functions are computed with the recursion $\varphi_n=\sqrt{2/n}\,q\,\varphi_{n-1}-\sqrt{(n-1)/n}\,\varphi_{n-2}$ and set to zero for $|q|>\sqrt{2N}+8$. The combs are truncated to $|q_{k,j}|\leq1.1\sqrt{2N}$ and, for the LGC, additionally to $c_{k,j}>10^{-14}\max_k c_{k,j}$, which discards only sub-Planck peaks accumulating at $q=0$. The codewords are normalized and then orthonormalized symmetrically, Eq.~\eqref{eq:Lowdin}.

\textit{Kraus operators.} With $G_N$ the $N\times N$ truncation of $(\aop^2-\adag{}^2)/2$, the squeezing operator is $\hat{S}(\eta)\to e^{\eta G_N}$, evaluated through an eigendecomposition of the Hermitian matrix $-iG_N$; it is exactly unitary on the truncated space. For real random squeezing, all $\hat{S}(\eta)$ are generated by the same operator, so the channel is diagonal in the eigenbasis $\{\ket{\lambda_k}\}$ of $-iG_N$: it maps $\rho_{kl}\mapsto e^{-\sigma^2(\lambda_k-\lambda_l)^2/2}\rho_{kl}$. We diagonalize this kernel (as for dephasing below), which gives an exact Kraus representation on the truncated space. We verified the exact representation against a uniform grid in $\eta$ with spacing $5\times10^{-3}$, which agrees to four digits. For arbitrary random squeezing, we write $\zeta=\eta e^{i\phi}$ with $\eta\in\mathbb{R}$ and $\phi\in[0,\pi)$, so that $d^2\zeta=|\eta|\,d\eta\,d\phi$ and $\hat{S}(\eta e^{i\phi})=\hat{R}(\phi/2)\hat{S}(\eta)\hat{R}^\dagger(\phi/2)$, with $\hat{R}(\theta)=e^{-i\theta\adag\aop}$. At fixed $\phi$, the average over $\eta$ is again diagonal in the eigenbasis of $-iG_N$, with the exact kernel
\begin{align}
    \int_{-\infty}^{\infty}\frac{|\eta|\,d\eta}{\sigma^2}\,e^{-\eta^2/\sigma^2}e^{i\eta(\lambda_k-\lambda_l)}=1-2x\,D(x),\qquad x=\frac{\sigma(\lambda_k-\lambda_l)}{2},
\end{align}
where $D(x)$ is the Dawson function; we diagonalize this kernel as above. The remaining average over $\phi$ is evaluated with an $L$-point trapezoid rule, $\phi_l=\pi l/L$, with $L=64$ for $N\leq400$ and $L=96$ for $N>400$; the result agrees with a brute-force grid in $(\eta,\phi)$ to better than $10^{-3}$ (relative). The Kraus operators of the $L$ angles are combined and compressed to at most $2N$ operators on the code space. Since this channel requires $L$ applications of $N\times N$ matrices, we restrict it to $\gamma\geq2.7\times10^{-2}$ in App.~\ref{app:OtherSqz}. For loss, we keep $\hat{A}_l$ for $l=0,\dots,l_{\max}$, with $l_{\max}$ the smallest $l$ such that $[(1-\eta)N]^l/l!\leq10^{-18}$ (an upper bound on the spectral norm of the Kraus operator, $\norm{\hat{A}_l}^2$, on the truncated space), capped at 200. For dephasing, we diagonalize the kernel $C_{mn}=e^{-\eta_\phi(m-n)^2/2}=\sum_k\lambda_k x_k x_k^\dagger$ and take $\hat{N}_k=\sqrt{\lambda_k}\,\text{diag}(x_k)$, keeping $\lambda_k>10^{-14}\max_k\lambda_k$; this reproduces $\rho_{mn}\mapsto C_{mn}\rho_{mn}$ exactly. Every Kraus set is trace preserving to $10^{-12}$ on the codewords.

\textit{Near-optimal infidelity.} With the orthonormalized codewords $\ket{\tilde{\mu}^\gamma}$ and $K$ Kraus operators, we form the $2K$ vectors $\ket{v_{i\mu}}=\hat{N}_i\ket{\tilde{\mu}^\gamma}$ and their Gram matrix $M_{(i\mu),(j\nu)}=\langle v_{i\mu}|v_{j\nu}\rangle$, which is the QEC matrix of Eq.~\eqref{eq:ZhengF}. Its square root is computed from a Hermitian eigendecomposition, and $\widetilde{\mathcal{F}}_{\text{opt}}=\frac{1}{4}\sum_{i,j}\left|\sum_\mu\left(\sqrt{M}\right)_{(i\mu),(j\mu)}\right|^2$. Working with the $2K\times2K$ matrix $M$ avoids any operation on the full $N$-dimensional space beyond applying the Kraus operators. As a check, Eq.~(S43) of Ref.~\cite{Zheng_NearOptPerf_2024} evaluated with the original codewords agrees with this result to a relative accuracy of $10^{-8}$ or better.

\begin{figure}[ht]
\centering
\includegraphics[scale=.88,trim={0cm 0cm 0cm 0cm}]{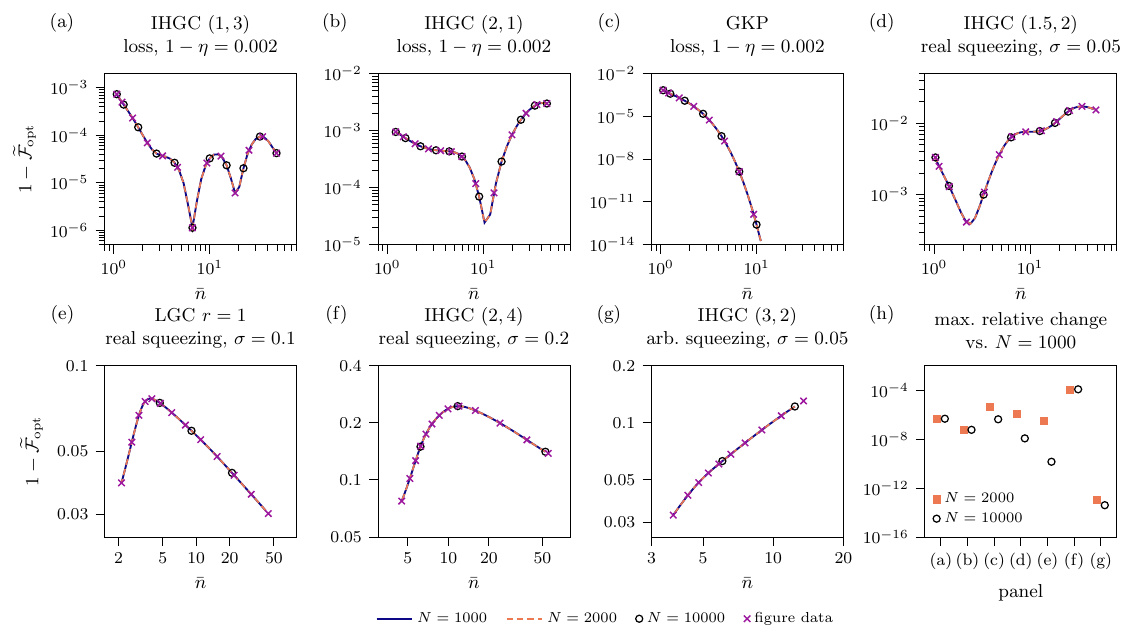}
\caption{\label{fig:Convergence} Convergence of the near-optimal infidelity in the Fock cutoff $N$. (a)--(g) Seven of the curves with the most structure, recomputed on a dense grid of $\gamma$ with the fixed cutoffs $N=1000$ (solid) and $N=2000$ (dashed), and at a subset of $\gamma$ with $N=10^4$ (circles), compared with the values obtained with the cutoff $N=1000$ used in Figs.~\ref{fig:NORIF_Sqz}, \ref{fig:NORIF_loss_deph}, \ref{fig:RealSqz_r_eps_dep} and~\ref{fig:ArbSqz_r_eps_dep} (crosses). IHGC parameters are given as $(r,\varepsilon)$. (h) Largest relative change of $1-\widetilde{\mathcal{F}}_{\text{opt}}$ over $\gamma$ from $N=1000$ to $N=2000$ (squares) and to $N=10^4$ (circles), for points with $1-\widetilde{\mathcal{F}}_{\text{opt}}>10^{-12}$.}
\end{figure}

\textit{Convergence in the Fock cutoff.} We recomputed seven of the curves with the most structure, including the sharp minima of the IHGC infidelity under loss and real squeezing, on a denser grid of 41--49 values of $\gamma$ at the fixed cutoffs $N=1000$ and $N=2000$, and at a subset of these values with $N=10^4$ (Fig.~\ref{fig:Convergence}). For the squeezing channels, these calculations are carried out in the even-photon-number subspace $\text{span}\{\ket{0},\ket{2},\dots,\ket{N-2}\}$: the codewords of all grid codes considered here are even in $q$ (their odd-photon-number weight is below $10^{-16}$), and squeezing and phase rotations conserve photon-number parity, so this restriction is exact and halves the dimension. Increasing the cutoff from $N=1000$ to $N=2000$ changes $1-\widetilde{\mathcal{F}}_{\text{opt}}$ by at most $4\times10^{-6}$ (relative, for $1-\widetilde{\mathcal{F}}_{\text{opt}}>10^{-12}$) on six of the seven curves; on the remaining one, the IHGC with $r=2$ and $\varepsilon=4$ under real random squeezing with $\sigma=0.2$, the largest change is $1.1\times10^{-4}$, at $\gamma=10^{-2}$. Increasing the cutoff to $N=10^4$ changes $1-\widetilde{\mathcal{F}}_{\text{opt}}$ by at most $5\times10^{-7}$ under loss and $1.2\times10^{-8}$ under real squeezing. The values obtained in the main text (crosses in Fig.~\ref{fig:Convergence}) lie on the converged curves. In particular, the sharp, non-monotonic features of the IHGC curves are not numerical artifacts. They occur where the leading Knill--Laflamme violation nearly vanishes: for the IHGC with $r=1$ and $\varepsilon=3$ under loss, the two minima at $\bar{n}\approx6.6$ and $\bar{n}\approx18$ coincide with near-zeros of the off-diagonal element $|\langle\tilde{0}^\gamma|\adag\aop|\tilde{1}^\gamma\rangle|$ ($1.4\times10^{-2}$ and $0.12$, compared with $0.4$--$2.3$ elsewhere). Because the IHGC peaks are not equally spaced, this element oscillates as $\gamma$ is varied, with successive near-zeros separated by a factor of about $e^{r}$ in $\bar{n}$.

\end{document}